\documentclass{SciPost}

\hypersetup{
    colorlinks,
    linkcolor={red!50!black},
    citecolor={blue!50!black},
    urlcolor={blue!80!black}
}

\IfFileExists{mathdesign.sty}{\usepackage[bitstream-charter]{mathdesign}}{\usepackage[T1]{fontenc}\usepackage{charter}}
\DeclareSymbolFont{usualmathcal}{OMS}{cmsy}{m}{n}
\DeclareSymbolFontAlphabet{\mathcal}{usualmathcal}

\usepackage{cite}
\usepackage{graphicx, amssymb, float, caption, appendix, booktabs, tikz}
\IfFileExists{dsfont.sty}{\usepackage{dsfont}}{\let\mathds\mathbf}
\usepackage[mathscr]{euscript}
\IfFileExists{esvect.sty}{\usepackage{mismath}}{}
\usetikzlibrary{arrows.meta,calc,decorations.pathmorphing,positioning}

\usepackage[hyperpageref]{backref}
\renewcommand*{\backref}[1]{}
\renewcommand*{\backrefalt}[4]{\ifcase #1 \or {\footnotesize [p.~#2]}\else {\footnotesize [p.~#2]}\fi}

\renewcommand*{\doi}[1]{\href{https://doi.org/#1}{doi:\nolinkurl{#1}}}  
\usepackage{indentfirst}   
\numberwithin{equation}{section}
\providecommand{\bigo}{\operatorname{O}}          
\providecommand{\sech}{\operatorname{sech}}

\providecommand{\artanh}{\operatorname{artanh}}
\providecommand{\arcosh}{\operatorname{arcosh}}

\providecommand{\Res}{\operatorname{Res}}
\newcommand{\iu}{\text{i}}                        
\newcommand{\eu}{\text{e}}                        
\providecommand{\re}{}\renewcommand{\re}{\text{Re}\,}
\providecommand{\im}{}\renewcommand{\im}{\text{Im}\,}

\newcommand{\Uone}{\text{U}(1)}
\newcommand{\AdS}{\text{AdS}}
\newcommand{\vol}{\text{vol}}
\newcommand{\rh}{r_h}
\newcommand{\rc}{r_c}
\newcommand{\lc}{\ell_c}
\newcommand{\jm}{j^{(-1)}}
\newcommand{\thc}{\vartheta_c}
\newcommand{\can}{c_{\text{an}}}
\newcommand{\nL}{n_{\text{L}}}                    
\newcommand{\LamL}{\Lambda_{\text{L}}}            
\newcommand{\cK}{\mathcal{K}}
\newcommand{\cO}{\mathcal{O}}
\newcommand{\cE}{\mathcal{E}}
\newcommand{\hg}{\hat\gamma}
\newcommand{\Fhyp}{{}_2F_1}

\begin{document}

\begin{center}{\Large \textbf{\color{scipostdeepblue}{
Relaxing axial charge in two dimensions:\\ $(-1)$-form symmetry and holography
}}}\end{center}

\begin{center}\textbf{
Arpit Das\,\textsuperscript{a,b,c$\spadesuit$} and
Samim Ul Islam\,\textsuperscript{d$\clubsuit$}
}\end{center}

\begin{center}
{\bf a} School of Mathematics and Maxwell Institute for Mathematical Sciences, University of Edinburgh, Edinburgh, EH9 3FD, U.K.
\\
{\bf b} Higgs Centre for Theoretical Physics, University of Edinburgh, Edinburgh EH8 9YL, U.K.
\\
{\bf c} Department of Astrophysics and High Energy Physics, S.N. Bose National Centre for Basic Sciences, Salt Lake, Kolkata 700106, India
\\
{\bf d}  Department of Mathematics and Physical Sciences, BRAC University, Kha 224 Pragati Sarani, Merul Badda, Dhaka 1212, Bangladesh
\\
$\spadesuit$ \href{mailto:adas95@bose.res.in}{\small adas95@bose.res.in}\,,\quad
$\clubsuit$ \href{mailto:samim.ul.islam.002323@gmail.com}{\small samim.ul.islam.002323@gmail.com}
\end{center}

\begin{abstract}
We study the relaxation of axial charge in $(1+1)$-dimensions, which is governed by the chiral anomaly: $\partial_i j^i_A=(q/\pi)E$ where $E$, the electric field, is the current of a $(-1)$-form symmetry with the $\theta$-angle as its background field. This is the sector of the $(3+1)$-dimensional problem which survives in a strong magnetic field, in the lowest Landau level. We construct a minimal holographic model, a compact Maxwell--BF theory in $\AdS_3$ whose propagating sector is locally a Proca field of mass $\nu$, and compare it with the bosonised Schwinger model. With asymptotic boundary conditions, the known BTZ response gives a relaxation rate linear in the mass: $\Gamma=2\pi T\nu$. With the source held fixed at a finite radial wall $\rc$ outside the horizon $\rh$ the rate is instead quadratic, $\Gamma=2\pi T\nu^2\log(\rc/\rh)+\bigo(\nu^4)$, which is precisely the hydrodynamic rate. The two regimes are joined by $\Gamma\simeq 2\pi T\nu\tanh[\nu\log(\rc/\rh)]$ and an exact integration of a radial shell shows that this crossover reflects the boundary condition and not the running of a fixed theory. With a dynamical boundary photon the axial density becomes a damped oscillator and in a controlled limit at non-zero temperature, the electric pole approaches the Schwinger mass with an exponentially small width set by the horizon.
\end{abstract}

\tableofcontents

\section{Introduction}\label{sec:intro}

In a $\Uone$ gauge theory coupled to massless fermions, the axial current is not conserved because of the Adler--Bell--Jackiw anomaly \cite{Adler:1969gk,Bell:1969ts}. What distinguishes this situation from an anomaly in a background field is that the operator on the right-hand side of the non-conservation equation is itself dynamical: the gauge field fluctuates, and hence the axial charge can relax even when no external field is applied \cite{Joyce:1997uy,Boyarsky:2011uy,Akamatsu:2013pjd,Figueroa:2017hun,Figueroa:2019jsi}. In $(3+1)$-dimensions the relevant operator is $F\wedge F$. In \cite{Das:2022auy} it was found useful to recast it in terms of the two-form current $J^{\mu\nu}$ of the magnetic one-form symmetry \cite{Gaiotto:2014kfa,Grozdanov:2016tdf}, so that the anomaly becomes $\partial_\mu j^\mu_A = k\,\epsilon_{\mu\nu\rho\sigma}J^{\mu\nu}J^{\rho\sigma}$ with $k$ being the anomaly coefficient. This formulation refers only to the symmetry currents, and it made it possible to ask, in a universal language, how the anomaly and the dynamics of the gauge field conspire to relax the axial charge.

Three results of this programme \cite{Das:2022auy, Das:2022fho, Das:2023nwl, Das:2024efs} serve as the motivation and starting point of the present work. First, a holographic model \cite{Maldacena:1997re,Gubser:1998bc,Witten:1998qj} in exactly this universality class was constructed in \cite{Das:2022auy} by dualising the bulk gauge field dual to the vector current -- which is the bulk counterpart of gauging the vector symmetry on the boundary. Second, an effective action for the resulting chiral magnetohydrodynamics (MHD) \cite{Boyarsky:2011uy,Hattori:2017usa} was proposed in \cite{Das:2022fho}. Third, the relaxation rate of the axial charge in a background magnetic field $B$ was found in all these descriptions, and confirmed by real-time lattice simulations in \cite{Das:2023nwl}, to take the hydrodynamic form which, in the conventions of \cite{Das:2024efs}, is given as:
\begin{equation}\label{eq:4drate}
\Gamma_A = \frac{64\,k^2B^2\rho}{\chi_A}\,,
\end{equation}
where $\rho$ is the one-form resistivity (obtained from the two-point function of $J^{\mu\nu}$ with itself) and $\chi_A$ the axial susceptibility. Thus, the rate is quadratic in the anomaly coefficient and is controlled by the dissipation of the electric field. It was moreover shown in \cite{Das:2024efs} that Eq.~\eqref{eq:4drate} follows from a Kubo formula for the topological density, and that thermal fluctuations do not generate a rate at vanishing magnetic fields.

The purpose of this paper is to carry out the analogous programme in $(1+1)$-dimensions, where everything can be pushed much further analytically. In two spacetime dimensions the chiral anomaly of a massless Dirac fermion of integer charge $q$ coupled to a compact gauge field $a$, with field strength $f\equiv da$ and electric field $E\equiv f^{tx}$, is given by:
\begin{equation}\label{eq:anomaly}
\partial_i j^i_A = \frac{q}{\pi}\,E = 2q\,\jm\,,\qquad \jm\equiv\frac{E}{2\pi}\,.
\end{equation}
The object which replaces the two-form current is now a scalar: $\jm$ is the current of a $(-1)$-form symmetry, whose background field is the periodic $\theta$-angle \cite{Aloni:2024jpb,Vandermeulen:2022edk,Cordova:2019jnf,Cordova:2019uob,Heidenreich:2020pkc}. Let us note the two features which make the two-dimensional problem simpler than the four-dimensional one. The anomaly in Eq.~\eqref{eq:anomaly} is linear, rather than quadratic, in the symmetry current. It follows that the axial charge can relax already in linear response about a state with vanishing background electric field. After dualising the vector gauge field, the minimal bulk model realises the anomaly with a compact scalar and a quadratic action, whereas the action of \cite{Das:2022auy} is non-linear and had to be expanded around a magnetic background. Furthermore, it is important to note that the quadratic action is a choice of dynamics and not a consequence of the anomaly: gauge-invariant self-interactions of the St\"uckelberg combination of the compact scalar and the axial gauge field preserve the same Ward identity. The quantity which plays the role of the product $kB$ in Eq.~\eqref{eq:4drate} is then a constant bulk mass $\nu$.

The two-dimensional problem is, moreover, not merely a simpler copy of the four-dimensional one: it is its strong-field regime. When the magnetic field is strong enough to confine the charged matter to the lowest Landau level, and for fields which are homogeneous in the plane transverse to it, the four-dimensional theory reduces to the two-dimensional one. Eq.~\eqref{eq:anomaly} is then the anomaly of a single Landau level, $\jm$ is the component of $J^{\mu\nu}$ along the transverse plane, the gauge coupling is $e^2=e_4^2\,qB/2\pi$ with $e_4$ the four-dimensional coupling, and the equations of chiral MHD which lead to Eq.~\eqref{eq:4drate} turn into their two-dimensional counterparts -- the factor $B^2$ cancelling against the degeneracy of the Landau level. Additionally, note that Eq.~\eqref{eq:4drate} was established at weak field: at larger fields the holographic rate of \cite{Das:2022auy} departs from it, and the approximation used there, in which the magnetic field does not backreact on the geometry, is justified at high temperature. In the opposite regime, the region near the horizon of the magnetised black brane is the product of a BTZ black hole \cite{Banados:1992wn} and the transverse plane \cite{DHoker:2009mm}. The BTZ black hole is the geometry on which we work. The reduction thus gives the present model a physical setting, in which the finite wall that we introduce below is the radius at which the description by the lowest Landau level ends.

Let us be precise about the status of this symmetry. In the classification of \cite{Aloni:2024jpb} the $(-1)$-form symmetry is a global symmetry, spontaneously broken, in pure Maxwell theory and in the massive Schwinger model, where the vacuum energy depends on $\theta$. At the massless point studied here $\theta$ can be absorbed by an axial rotation, and the symmetry is gauged. Eq.~\eqref{eq:anomaly} is the local statement of this gauging, with the axial current as the St\"uckelberg partner of $\jm$, and the bulk mass $\nu$ is its holographic counterpart. This is where the two-dimensional problem departs from the four-dimensional one, in which the magnetic one-form symmetry remains a global symmetry. Accordingly, we use $\jm$ as the operator which organises the dynamics, and not as the current of a symmetry that provides selection rules.

The gap we wish to fill is the following. Although Eq.~\eqref{eq:anomaly} is often interpreted as a statement about relaxation, it is an operator relation, and it is not clear a priori how much of the dynamics it determines. The two-dimensional model is a laboratory in which one can separate three questions that are easily conflated in more complicated settings:
\begin{itemize}
\item what the anomaly equation itself determines;
\item what follows once kinetic terms, a state and boundary conditions have been specified;
\item which compact, global data belong to the theory and are invisible to its local equations.
\end{itemize}
The first question above has a simple but instructive answer. Integrating Eq.~\eqref{eq:anomaly} over a spatial circle gives $\dot Q_A=(q/\pi)\int dx\,E$. This is a transfer law: it says what changes the axial charge. In the massless Schwinger model \cite{Schwinger:1962tp}, where the gauge dynamics is solvable, the axial density does not relax at all; it oscillates coherently at the Schwinger mass. A thermal holographic system, in contrast, can absorb energy through its horizon, and then the same Ward identity coexists with a dissipative pole. Therefore, a common anomaly is a compatibility condition between descriptions and not an equivalence of their dynamics. In this work, we attempt to make this statement quantitative.

Our strategy follows the procedure of \cite{Das:2022auy}. We first set up the two-dimensional problem and obtain the elementary hydrodynamic estimate of the relaxation rate, which is the direct analogue of Eq.~\eqref{eq:4drate}; we then collect exact benchmarks from the bosonised Schwinger model. Next, we construct the holographic model. We start from two compact $\Uone$ gauge fields $A$ and $V$ in $\AdS_3$, with independent Maxwell couplings and an integer BF coupling $K\,A\wedge dV/2\pi$, which is the three-dimensional counterpart of the mixed Chern--Simons term of \cite{Das:2022auy}. Dualising $V$ gives a compact scalar $\thc$ which appears only through the St\"uckelberg combination $d\thc-KA$; locally the theory is a Proca field of mass $\nu$ in units of the $\AdS$ radius, and $\nu$ can be made small by adjusting the continuous kinetic couplings at fixed integer anomaly coefficient $K=2q$. We then solve this model at finite temperature, first with asymptotic boundary conditions and then with a wall at finite radius, which plays the role of the cutoff surface on which the boundary conditions of \cite{Das:2022auy} were imposed. Finally, we interpret the wall in the Wilsonian sense, integrate the boundary photon, and compute the diffusion constant and the Kubo formula for the rate.

Our results are the following. On the field-theory side, bosonisation gives the complete, momentum-dependent $\theta$ response of the massless Schwinger model:
\begin{equation}\label{eq:introchi}
\chi_E(p)=\frac{e^2}{4\pi^2}\,\frac{p^2}{p^2+M^2}\,,\qquad M^2\equiv\frac{e^2q^2}{\pi}\,,
\end{equation}
which vanishes at zero momentum because a local contact term cancels the pole term. This is the benchmark with which the electric response of the holographic model will be compared.

With asymptotic boundary conditions the holographic response is known \cite{Birmingham:2001pj,Chang:2014jna}: on the BTZ black hole the lowest axial pole sits at $\omega=-2\pi\iu T\nu$ for generic non-integer $\nu$. We review this in our conventions, and note that as $\nu\to0$ the residue of this pole vanishes as $\nu^2$ and the asymptotic boundary problem itself changes.

\begin{figure}[t]
\centering
\includegraphics[width=\textwidth]{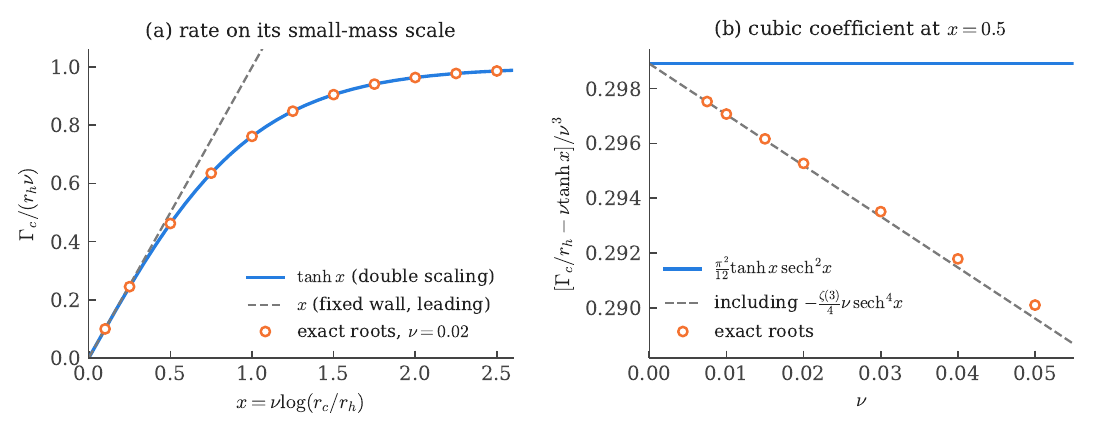}
\caption{(a) The normalised slow rate in the double-scaling limit compared with exact roots of the hypergeometric wall determinant at $\nu=0.02$. The dashed line is the leading fixed-wall result, whose failure at $x\sim\bigo(1)$ displays the non-uniformity. (b) The coefficient of the cubic correction at $x=0.5$ approaches the analytic value as $\nu\to0$, with the slope predicted by the quartic term of Eq.~\eqref{eq:rateDSdir}.}
\label{fig:crossover}
\end{figure}

Our main results concern the response defined at a finite radius $r=\rc$ outside the horizon at $r=\rh=2\pi T$. Let $\lc\equiv\log(\rc/\rh)$ and $x\equiv\nu\lc$. With the temporal source $B_t$ held fixed at the wall, the slow pole is:
\begin{equation}\label{eq:introrate}
\begin{split}
\frac{\Gamma_c}{\rh}&=\nu^2\lc+\bigo(\nu^4)\qquad(\lc\ \text{fixed})\,,\\
\frac{\Gamma_c}{\rh}&=\nu\tanh x+\frac{\pi^2}{12}\,\nu^3\tanh x\,\sech^2x+\bigo(\nu^4)\qquad(x\ \text{fixed})\,.
\end{split}
\end{equation}
The first line is precisely the two-dimensional version of Eq.~\eqref{eq:4drate}: we show that it equals the square of the anomaly coefficient times the resistivity of the photon sector, divided by the axial susceptibility. Thus, as in four dimensions, the holographic model agrees with elementary hydrodynamics when the anomaly-induced mass is small. The second line shows that the analytic quadratic law at a fixed wall and the non-analytic linear law at the asymptotic boundary are two iterated limits of one function, which we display in Figure~\ref{fig:crossover}. The pole carries a fraction $\sech^2x$ of the static susceptibility, so that as $x\to\infty$ its rate approaches $2\pi T\nu$ while its weight disappears. We compute the expansion through $\bigo(\nu^5)$, find the exact range of stable mixed boundary conditions together with the critical slowing down at its edge.

By integrating a radial shell exactly we then show that the poles and residues of a fixed UV theory are independent of the matching radius; the crossover in Eq.~\eqref{eq:introrate} is therefore a statement about the boundary condition placed at the outer surface. We next give the boundary photon a Maxwell action and integrate it in a fully specified compact ensemble, which turns the scalar response into the dynamical electric field, $\partial_ij^i_A=Kf_{tx}/2\pi$, and modifies the density determinant. At weak mass the gauged density response is the damped oscillator of the hydrodynamic estimate, with the horizon supplying the Ohmic term. The compact integral also permits a direct test in the gauge-invariant electric field. At fixed proper temperature and boundary coupling we exhibit a family of bulk couplings along which the electric pole recovers the mass and the residue of the one-flavour Schwinger model, and we compute its residual linewidth from the ingoing flux at the horizon. Returning to the wall with fixed $B_t$, we finally compute the diffusion constant $D_c=\lc/\rh$, and show that the relaxation rate is given by a Kubo formula for the scalar operator once the limits are taken in the appropriate order.

Let us comment on the relation to other approaches. Locally, the propagating system we study is equivalent to a pair of Maxwell--Chern--Simons fields of opposite helicity, and the corresponding $\AdS_3$ correlators have been studied in the literature before \cite{Andrade:2011sx,Chang:2014jna,Jensen:2010em,Birmingham:2001pj,Carmi:2026pqm}. Holographic models of two-dimensional gauge theory built on $\AdS_3$ Chern--Simons and Maxwell terms \cite{Yee:2011yn,Faulkner:2012gt}, and the general relation between bulk boundary conditions and boundary higher-form symmetries \cite{Hofman:2017vwr,Grozdanov:2017kyl,DeWolfe:2020uzb}, are equally relevant. Massive $p$-forms with mixed boundary conditions have recently been treated in generality, and perturbatively in the mass, in \cite{Pinheiro:2025fqg,Pinheiro:2026ihi}; the massive case in which $d-2p+3$ equals three is set aside in \cite{Pinheiro:2025fqg}, and this is exactly a one-form in $\AdS_3$. The present paper therefore treats the marginal case left open therein, and does so exactly in $\nu$.

Along the way we will see that two conclusions which seem to follow from the anomaly alone do not survive. There is no universal relaxation rate proportional to the anomaly coefficient, and a strict zero-frequency topological Kubo limit can vanish while the axial charge has a finite relaxation rate \cite{Bigazzi:2018ulg,Iatrakis:2015fma}.

The paper is organised as follows. In Section~\ref{sec:benchmark} we discuss the two-dimensional field theory, its $(-1)$-form symmetry, the hydrodynamic estimate of the relaxation rate and its realisation in the lowest Landau level. Section~\ref{sec:model} constructs the holographic model and its dictionary, and Section~\ref{sec:asymptotic} reviews its solution with asymptotic boundary conditions. Section~\ref{sec:wall} contains the finite-wall analysis, Section~\ref{sec:shell} its Wilsonian interpretation and Section~\ref{sec:photon} the integration of the boundary photon. The diffusion constant, the hydrodynamic interpretation of the rate and its Kubo formula are obtained in Section~\ref{sec:transport}. We conclude with Section~\ref{sec:discussion}.

\section{The two-dimensional problem}\label{sec:benchmark}

In this section we study an exactly solvable theory in which every statement about Eq.~\eqref{eq:anomaly} can be checked. The massless Schwinger model is such a theory \cite{Schwinger:1962tp,Coleman:1976uz}. The main point of this section is to compute the observables against which a holographic model should be compared, and to identify the data that a local quadratic bulk action does not encode.

\subsection{The anomaly, the \texorpdfstring{$\theta$}{theta}-angle and the \texorpdfstring{$(-1)$}{(-1)}-form symmetry}\label{sec:minusone}

Let $a$ be a compact $\Uone$ gauge field on a closed oriented Euclidean space $\Sigma$, with field strength $f\equiv da$ \footnote{We use Euclidean signature to state these global data, since flux quantisation and the periodicity of $\theta$ are properties of the path integral on a closed surface -- the dynamics is discussed in Lorentzian signature.}. Thus, we have:
\begin{equation}\label{eq:compact}
\frac{1}{2\pi}\int_\Sigma f\in\mathbb{Z}\,,\qquad W_Q(C)\equiv\exp\Big(\iu Q\oint_C a\Big)\,,\quad Q\in\mathbb{Z}\,,
\end{equation}
where $W_Q(C)$ denotes the Wilson line. The topological coupling of the theory is the $\theta$-term \cite{Coleman:1975pw,Coleman:1976uz}:
\begin{equation}\label{eq:thetaterm}
S_\theta=\frac{\iu}{2\pi}\int_\Sigma\theta f=\iu\int_\Sigma\theta\,\jm\,\vol_\Sigma\,,\qquad\theta\sim\theta+2\pi\,.
\end{equation}
The dynamical Dirac fermion has charge $q\in\mathbb{Z}_{>0}$ and the Maxwell term is $\frac{1}{2e^2}\int f\wedge\star f$~\footnote{Throughout, the upright $\eu$ denotes Napier's constant and the italic $e$ the gauge coupling.}. In Lorentzian signature, with $E\equiv f^{tx}$, we choose the orientation of the axial current so that Eq.~\eqref{eq:anomaly} holds. The integer $2q$ multiplying $\jm$ is fixed by compactness.

The phrase ``$(-1)$-form symmetry'' requires some explanation, since there are no operators supported on submanifolds of dimension: $-1$. Recall that the magnetic symmetry of a $\Uone$ gauge theory in $d$ dimensions has the conserved current $\star f$, which is a $(d-2)$-form and generates a $(d-3)$-form symmetry \cite{Gaiotto:2014kfa,McGreevy:2022oyu}. For $d=4$ this is the one-form symmetry of \cite{Das:2022auy}; for $d=2$ the same counting gives a $(-1)$-form symmetry. What this means operationally is that the background field is a periodic scalar $\theta$, coupled to the scalar current $\jm$, and that the symmetry operator fills spacetime: $\exp\big(\iu\eta\int_\Sigma f/2\pi\big)$ acts on the flux sector $n_f\equiv\int_\Sigma f/2\pi$ by the phase $\eu^{\iu\eta n_f}$. Turning on a constant $\theta$ weights the flux sector $n_f$ by $\eu^{-\iu n_f\theta}$, which is why $\theta\sim\theta+2\pi$.

Note that the existence of this periodic source does not imply that theories at different values of $\theta$ are equivalent, nor that an interface between them is topological. In pure Maxwell theory the vacuum energy is a non-trivial function of $\theta$, which in the language of \cite{Aloni:2024jpb} diagnoses spontaneous breaking of the $(-1)$-form symmetry. The massless Schwinger model, in which $\theta$ can be absorbed by an axial rotation, is instead naturally described as a theory in which this symmetry has been gauged by the bosonised fermion.

\subsection{Hydrodynamic estimate of the relaxation rate}\label{sec:hydro}

We now repeat, in two dimensions, the elementary chiral MHD argument which leads to Eq.~\eqref{eq:4drate}. The argument is physically instructive but, as in four dimensions, it is not universal: it assumes constitutive relations which the anomaly alone does not supply~\footnote{For the constitutive relations of hydrodynamics with an anomalous current in a background gauge field see \cite{Son:2009tf} in four dimensions and \cite{Dubovsky:2011sk,Jain:2012rh} in two.}. It will tell us what a relaxation rate can depend on, and we shall compare it with the holographic model in Sections~\ref{sec:photon} and~\ref{sec:transport}.

Consider a homogeneous configuration. Let us denote the anomaly coefficient in Eq.~\eqref{eq:anomaly} by $\can\equiv q/\pi$, the axial charge density by $n_A\equiv j^t_A$, and the axial susceptibility by $\chi_A$, so that $n_A=\chi_A\mu_A$ for an axial chemical potential $\mu_A$. The anomaly equation then becomes:
\begin{equation}\label{eq:transfer}
\dot n_A=\can\,E\,.
\end{equation}
This equation contains two dynamical quantities and does not close on $n_A$. For closure, we need the equation of motion of the electric field. In two dimensions there is no magnetic field, and Amp\`ere's law reduces to $\dot E=-e^2j_{\text{el}}$, where $j_{\text{el}}$ is the spatial component of the electric current. We now assume that this current is the sum of an anomalous part and an Ohmic part:
\begin{equation}\label{eq:constitutive}
j_{\text{el}}=\can\,\mu_A+\sigma E\,,
\end{equation}
where $\sigma$ is the electric conductivity of the medium. The first term is the two-dimensional counterpart of the chiral magnetic effect \cite{Vilenkin:1980fu,Kharzeev:2007jp,Fukushima:2008xe,Landsteiner:2016led}: an axial chemical potential drives an electric current with the same coefficient $\can$ that appears in the anomaly~\footnote{For a free Dirac fermion this is the two-dimensional relation between the vector and axial currents, $j^i_V=\epsilon^{ij}j_{A,j}$ up to orientation, which gives $j_{\text{el}}=q\,n_A$, together with $\chi_A=1/\pi$.}. Eliminating $E$ between Eqs.~\eqref{eq:transfer} and~\eqref{eq:constitutive} gives a closed equation for the axial density:
\begin{equation}\label{eq:oscillator}
\ddot n_A+e^2\sigma\,\dot n_A+M^2n_A=0\,,\qquad M^2\equiv\frac{e^2\can^2}{\chi_A}\,.
\end{equation}
Thus, the axial density is a damped oscillator. Its frequencies are:
\begin{equation}\label{eq:oscroots}
\omega_\pm=-\frac{\iu e^2\sigma}{2}\pm\sqrt{M^2-\frac{e^4\sigma^2}{4}}\,.
\end{equation}

Two limits of Eq.~\eqref{eq:oscillator} are important:
\begin{enumerate}
\item No Ohmic sector: $\sigma=0$. This is the massless Schwinger model, for which $\can=q/\pi$ and $\chi_A=1/\pi$, so that $M^2=e^2q^2/\pi$. The axial charge oscillates at the Schwinger mass and there is no damping.
\item Overdamped regime: $e^2\sigma\gg M$. Here the displacement term $\dot E$ can be neglected in Amp\`ere's law, exactly as in the derivation of Eq.~\eqref{eq:4drate}. Then $j_{\text{el}}=0$ gives $E=-\can\mu_A/\sigma$, and Eq.~\eqref{eq:transfer} becomes $\dot n_A=-\Gamma_An_A$ with:
\begin{equation}\label{eq:hydrorate}
\Gamma_A=\frac{\can^2}{\sigma\,\chi_A}=\frac{\can^2\rho}{\chi_A}\,,\qquad\rho\equiv\frac{1}{\sigma}\,.
\end{equation}
\end{enumerate}
Eq.~\eqref{eq:hydrorate} is the two-dimensional analogue of Eq.~\eqref{eq:4drate}: the rate is quadratic in the anomaly coefficient and proportional to the electric resistivity, and the factor $B^2$ is absent because the anomaly is linear in the electric field.

The Ohmic term in Eq.~\eqref{eq:constitutive} is a consistent phenomenological enlargement of the Schwinger model, but it describes additional degrees of freedom; it is not a second constitutive relation for the current already represented by $n_A$. Underdamped, overdamped and, as we shall see, black-hole relaxation are thus different dynamical completions of one Ward identity. In the holographic model the horizon will supply the Ohmic sector, and both Eq.~\eqref{eq:oscillator} and Eq.~\eqref{eq:hydrorate} will be recovered with definite values of $\sigma$ and $\chi_A$.

\subsection{A physical realisation: the lowest Landau level}\label{sec:LLL}

The estimate of Section~\ref{sec:hydro} is more than an analogue of Eq.~\eqref{eq:4drate}: it is the form which the four-dimensional problem takes in a strong magnetic field. To see this, let us return to four dimensions and consider a Dirac fermion of charge $q$ coupled to a $\Uone$ gauge field with Maxwell term $\frac{1}{2e_4^2}\int f\wedge\star f$, where $e_4$ is dimensionless, in a background magnetic field $B>0$ along $x$. The transverse motion of the fermion is quantised into Landau levels, and when $\sqrt{qB}$ is large compared with the temperature and the chemical potentials only the lowest level is occupied~\footnote{At zero temperature the magnetic field also generates a fermion mass, which is exponentially small at weak coupling \cite{Gusynin:1995nb,Miransky:2015ava}. We take the temperature to be large compared with it, so that the fermions can be treated as massless.}. The fermions of this level are frozen in the transverse plane and move freely along the field: there is one two-dimensional Dirac fermion for each unit of flux, and its chirality is the four-dimensional one \cite{Nielsen:1983rb,Gusynin:1995nb,Miransky:2015ava}. The number of such fermions per unit transverse area, and the scale above which this description ends, are:
\begin{equation}\label{eq:nL}
\nL\equiv\frac{qB}{2\pi}\,,\qquad\LamL\equiv\sqrt{qB}\,.
\end{equation}

Let us now restrict to configurations which are homogeneous in the transverse plane, with longitudinal electric field $E\equiv f^{tx}$. Every density of the charged matter is then $\nL$ times a two-dimensional one, so that $n^{(4)}_A=\nL\,n_A$ and $j^{(4)}_{\text{el}}=\nL\,j_{\text{el}}$, where the superscript denotes a four-dimensional quantity. The anomaly and Amp\`ere's law, which has no curl term in this sector, become:
\begin{equation}\label{eq:LLLreduction}
\begin{split}
&\partial_\mu j^{\mu\,(4)}_A=\frac{q^2}{2\pi^2}\,EB=\nL\,\frac{q}{\pi}\,E\,,\\
&\dot E=-e_4^2\,j^{(4)}_{\text{el}}=-e_4^2\,\nL\,j_{\text{el}}\,.
\end{split}
\end{equation}
The first line is $\nL$ times Eq.~\eqref{eq:anomaly}, so that the integer $2q$ in that equation is the anomaly of a single Landau level \cite{Nielsen:1983rb,Sadooghi:2006sx}. The second line is the two-dimensional Amp\`ere law of Section~\ref{sec:hydro} with:
\begin{equation}\label{eq:e2LLL}
e^2\equiv e_4^2\,\nL=\frac{e_4^2\,qB}{2\pi}\,.
\end{equation}
Thus, the dimensionful coupling $e$ is not an independent parameter of this realisation: it is set by the magnetic field. The higher-form currents are related in the same way. On this background the instanton density $f\wedge f/8\pi^2$ is $(\nL/q)\,\jm$ times the volume form, so that the $\theta$-angle multiplies the same operator in four and in two dimensions. In terms of the two-form current of \cite{Das:2022auy}, the component $J^{tx}$ is the flux density, which is conserved and fixed, and the component $J^{yz}$ along the transverse plane is the longitudinal electric field. Hence the anomaly, which is quadratic in $J^{\mu\nu}$, is linear about the magnetic background, and $\jm$ is the transverse component of the two-form current. Note that the photon is neutral and is not confined to the lowest Landau level. The identification therefore holds for fields which are homogeneous, or slowly varying, in the transverse plane; outside this sector the infrared dynamics of four-dimensional electrodynamics differs from that of the Schwinger model \cite{Miransky:2015ava}.

Two consequences of the above are important to note. The first concerns the gap. For free fermions in the lowest Landau level one has $\chi_A=1/\pi$ and $j_{\text{el}}=q\,n_A$, there is no Ohmic sector, and Eq.~\eqref{eq:oscillator} describes an undamped oscillation of the axial charge and of the electric field at the frequency:
\begin{equation}\label{eq:photonmass}
M^2=\frac{e^2q^2}{\pi}=\frac{e_4^2\,q^3B}{2\pi^2}\,,
\end{equation}
which for $q=1$ is $2\alpha B/\pi$ with $\alpha\equiv e_4^2/4\pi$. This is the mass which the longitudinal photon acquires in the lowest Landau level \cite{Miransky:2015ava}, and the oscillation is the mixing of the plasmon with the chiral magnetic wave \cite{Kharzeev:2010gd} studied in real-time lattice simulations in \cite{Buividovich:2016ulp}, where the gap $\sqrt{B/2\pi^2}$ found at unit charge and coupling agrees with Eq.~\eqref{eq:photonmass} (see also \cite{Hanai:2025ads}). The $\theta$ response which we compute in Section~\ref{sec:boson} and the electric pole of Section~\ref{sec:electricpole} are thus the response and the collective mode of this photon. The second consequence concerns relaxation. Let the medium have, in addition to the chiral magnetic current, a longitudinal Ohmic conductivity $\sigma^{(4)}_\parallel=\nL\,\sigma$, and let its axial susceptibility be $\chi^{(4)}_A=\nL\,\chi_A$. The chiral magnetic current is $(q^2/2\pi^2)\mu_AB=\nL\,\can\,\mu_A$, so that the constitutive relation of chiral MHD is $\nL$ times Eq.~\eqref{eq:constitutive}, and its homogeneous equations are Eqs.~\eqref{eq:transfer}--\eqref{eq:oscillator}. In particular, writing the four-dimensional anomaly as $\can^{(4)}EB$ with $\can^{(4)}\equiv q^2/2\pi^2$, the overdamped rate is:
\begin{equation}\label{eq:rateLLL}
\Gamma_A=\frac{\big(\can^{(4)}\big)^2B^2}{\sigma^{(4)}_\parallel\,\chi^{(4)}_A}=\frac{\can^2\,\nL^2}{\nL\sigma\;\nL\chi_A}=\frac{\can^2}{\sigma\,\chi_A}\,.
\end{equation}
The first expression is Eq.~\eqref{eq:4drate} and the last is Eq.~\eqref{eq:hydrorate}~\footnote{With $J^{\mu\nu}=\frac12\epsilon^{\mu\nu\rho\sigma}f_{\rho\sigma}$ one has $\epsilon_{\mu\nu\rho\sigma}J^{\mu\nu}J^{\rho\sigma}=8\,(J^{tx}J^{yz}+J^{ty}J^{zx}+J^{tz}J^{xy})$, so that $\can^{(4)}$ corresponds to $8k$ up to the normalisation of the gauge field, and $\rho=1/\sigma^{(4)}_\parallel$.}. Thus, Eq.~\eqref{eq:hydrorate} is Eq.~\eqref{eq:4drate} evaluated in the lowest Landau level: the factor $B^2$ has cancelled against the degeneracy of the level, which enters the susceptibility and the conductivity once each. It follows that the quadratic growth of the rate with the magnetic field, which holds at weak field where $\chi^{(4)}_A$ and $\sigma^{(4)}_\parallel$ are set by the temperature, cannot persist once $\LamL$ exceeds the temperature. Beyond that point the field enters only through $e^2$ in Eq.~\eqref{eq:e2LLL} and through the two-dimensional data $\sigma$ and $\chi_A$, and whether the axial charge relaxes or oscillates is decided, as in Eq.~\eqref{eq:oscroots}, by comparing $e^2\sigma$ with $M$.

The same reduction can be followed in the bulk. In the dualised variables of \cite{Das:2022auy}, the field dual to the axial current acquires on the magnetic background a mass equal to $8k$ times the proper flux density at each radius~\footnote{The quadratic term of the action of \cite{Das:2022auy}, evaluated on a background three-form equal to $h$ times the volume form of the directions $(r,t,x)$, is a Proca term of mass $8kh$ for the components of the axial field along those directions. On the black brane in $\AdS_5$ used there $h=b/r^2$, with $b$ the magnetic field, which reproduces the static equation given in that work.}. There the background was the black brane in $\AdS_5$, on which the proper flux density decays towards the boundary. This neglects the backreaction of the magnetic field on the geometry, which is justified at high temperature, and it was noted in \cite{Das:2022auy} that at low temperature the background should be replaced by a magnetic brane. The magnetic brane of \cite{DHoker:2009mm} interpolates between $\AdS_5$ at large radius and a region near the horizon which is the product of $\AdS_3$ and the transverse plane, with a BTZ black hole in place of $\AdS_3$ at small non-zero temperature~\footnote{A dimensional reduction of this kind was found at strong field in \cite{Basar:2012gh}, for the Chern--Simons diffusion rate of a holographic plasma, which grows linearly with the magnetic field.}. In that region the proper flux density is constant. Thus, a transversely homogeneous perturbation there is a field of constant mass on the BTZ black hole, which is locally the model of Section~\ref{sec:model}: the BF coupling of that model is the mixed Chern--Simons term evaluated on the flux, as we note below Eq.~\eqref{eq:Spre}, and its compact scalar is the transverse component of the bulk two-form. The BTZ region extends from the horizon, at $\rh=2\pi T$, to a radius $\rc$ set by $\LamL$, beyond which the geometry opens up into $\AdS_5$. Hence:
\begin{equation}\label{eq:lcLLL}
\lc=\log\frac{\rc}{\rh}=\log\frac{\LamL}{T}+\bigo(1)\,.
\end{equation}

Eq.~\eqref{eq:lcLLL} provides a physical interpretation of the model, which we now spell out. With this interpretation the wall of Section~\ref{sec:wall} is not an arbitrary regulator but the scale at which the lowest Landau level ceases to describe the charged matter, the horizon supplies the Ohmic sector of Eq.~\eqref{eq:constitutive}, and the results quoted in Eq.~\eqref{eq:introrate} become statements about the dependence of the relaxation rate on the magnetic field and on the temperature at strong field. Two quantities enter this interpretation as parameters. The first is the mass $\nu$, which is set by the kinetic couplings and which we keep free~\footnote{In the near-horizon region of \cite{DHoker:2009mm} the proper flux density is fixed by the field equations and depends neither on $B$ nor on $T$. The mass of such an embedding is therefore a constant, as befits the anomaly of a single Landau level.}. The second is the boundary condition which the outer region induces at $\rc$. We shall see in Sections~\ref{sec:wall} and~\ref{sec:shell} that, within the family of mixed boundary conditions, a change of this condition is equivalent to a change of the constant in Eq.~\eqref{eq:lcLLL}, so that it is contained in the $\bigo(1)$ term there. Fixing both parameters requires the solution of the five-dimensional problem on the magnetic brane, which we leave for future work. Systems in which this regime is of interest include strongly magnetised relativistic plasmas, and Weyl and Dirac semimetals in the quantum limit, in which the transport is carried by the chiral Landau level \cite{Nielsen:1983rb,Son:2012bg,Miransky:2015ava,Armitage:2017cjs}.

\subsection{Bosonisation and the complete \texorpdfstring{$\theta$}{theta} response}\label{sec:boson}

We now turn to exact results. Let us introduce the compact boson $\varphi\sim\varphi+2\pi$ of the bosonised fermion \cite{Coleman:1974bu,Mandelstam:1975hb}. In terms of this boson the Euclidean action is:
\begin{equation}\label{eq:SEboson}
S_E=\int\Big[\frac{1}{2e^2}f\wedge\star f+\frac{1}{8\pi}d\varphi\wedge\star d\varphi+\frac{\iu}{2\pi}(\theta+q\varphi)f\Big]\,.
\end{equation}
Here the axial anomaly has become a classical statement: the fermion current is $j^i_V=\epsilon^{ij}\partial_j\varphi/2\pi$ (up to orientation), so that the coupling of the gauge field to the charge-$q$ fermion is the term $\iu q\varphi f/2\pi$, which has the same form as the $\theta$-term. Since $f$ appears algebraically, it can be integrated out. The saddle is imaginary, $f=-\frac{\iu e^2}{2\pi}(\theta+q\varphi)\,\vol_\Sigma$, and one finds:
\begin{equation}\label{eq:SEeff}
S_E[\varphi,\theta]=\int d^2x\Big[\frac{1}{8\pi}(\partial\varphi)^2+\frac{e^2}{8\pi^2}(\theta+q\varphi)^2\Big]\,.
\end{equation}
In terms of the canonical field $\Phi\equiv\varphi/(2\sqrt{\pi})$ this is a free boson of mass $M=e q/\sqrt{\pi}$, displaced by $\theta/(2q\sqrt{\pi})$. Neither $M$ nor the vacuum energy depends on a constant $\theta$, which can be removed by shifting $\varphi$.

This does not mean that a spacetime-dependent $\theta$ is invisible. In momentum space the action in Eq.~\eqref{eq:SEeff} is:
\begin{equation}\label{eq:SEmom}
S_E=\frac12\int_p\Big[\varphi(-p)\frac{p^2+M^2}{4\pi}\varphi(p)+\frac{e^2q}{2\pi^2}\theta(-p)\varphi(p)+\frac{e^2}{4\pi^2}\theta(-p)\theta(p)\Big]\,.
\end{equation}
Since the fluctuation determinant is independent of $\theta$, completing the square gives the exact quadratic generating functional $W_E[\theta]-W_E[0]=\frac12\int_p\theta(-p)\chi_E(p)\theta(p)$, with:
\begin{equation}\label{eq:chiE}
\chi_E(p)=\frac{e^2}{4\pi^2}\,\frac{p^2}{p^2+M^2}=\underbrace{\frac{e^2}{4\pi^2}}_{\text{contact}}-\underbrace{\frac{e^2}{4\pi^2}\,\frac{M^2}{p^2+M^2}}_{\text{screening}}\,.
\end{equation}

The cancellation at $p=0$ is now explicit. The contact term is required by the microscopic $\theta$ coupling: dropping it while keeping the pole would produce a non-zero topological susceptibility, while keeping only $\chi_E(0)=0$ would discard the entire screening length $M^{-1}$. Continuing $p^2\to k^2-(\omega+\iu0)^2$, the poles sit at $\omega=\pm\sqrt{k^2+M^2}-\iu0$. They are stable massive excitations; a black-hole pole at $\omega=-2\pi\iu T\nu$ describes different dynamics unless further structure is supplied.

\subsection{Compactness and the residual chiral symmetry}\label{sec:universes}

The quadratic potential in Eq.~\eqref{eq:SEeff} is only one branch of a family labelled by an integer $n$, in which $\theta+q\varphi$ is replaced by $\theta+q\varphi-2\pi n$, with the identification $(\varphi,n)\sim(\varphi+2\pi,n+q)$. The integer appears upon quantising the spatial holonomy $h\equiv\oint a\sim h+2\pi$, whose conjugate, the electric displacement, is integral:
\begin{equation}\label{eq:displacement}
\frac{E}{e^2}+\frac{\theta+q\varphi}{2\pi}=n\,,\qquad E=e^2\Big(n-\frac{\theta+q\varphi}{2\pi}\Big)\,.
\end{equation}
There are $q$ inequivalent values of $n$ mod $q$, which label the superselection sectors of the charge-$q$ theory, each containing one free boson of mass $M$ \cite{Anber:2018jdf,Armoni:2018bga,Misumi:2019dwq,Honda:2022edn}. A local gauge-invariant operator cannot change $n$ mod $q$, and a shift of $\theta$ by $2\pi$, which is a symmetry of the full theory, permutes these sectors. The axial rotation $\psi\to\eu^{\iu\alpha\gamma_*}\psi$ acts on the boson by $\varphi\to\varphi+2\alpha$, and its anomalous variation is compensated by the spurion transformation $\theta\to\theta-2q\alpha$. At fixed $\theta$ only $2q\alpha\in2\pi\mathbb{Z}$ survives. This is the usual $\mathbb{Z}_{2q}$ remnant on fermions, whose order-two element is fermion parity and is a gauge transformation, so that the group acting faithfully on gauge-invariant local operators is $\mathbb{Z}_q$.

It is useful to rephrase these statements as quantum mechanics \cite{Manton:1985jm,Hetrick:1988yg}. On a spatial circle of length $L$ the only gauge-invariant mode of the photon is the holonomy $h$, and the Maxwell action with its $\theta$ term reduces to:
\begin{equation}\label{eq:particle}
S=\int dt\,\Big[\frac{\dot h^2}{2e^2L}+\frac{\theta}{2\pi}\,\dot h\Big]\,,\qquad h\sim h+2\pi\,,
\end{equation}
which is the action of a particle on a circle \cite{Gaiotto:2017yup}. The current of the $(-1)$-form symmetry, integrated over space, is the velocity $\dot h/2\pi$, the background $\theta$ is the $\theta$-angle of the particle, and the integer in Eq.~\eqref{eq:displacement} is its momentum. Integrating Eq.~\eqref{eq:anomaly} over the circle gives $\dot Q_A=(q/\pi)\dot h$ for the axial charge $Q_A$, so that the combination:
\begin{equation}\label{eq:Qtilde}
\tilde Q_A\equiv Q_A-\frac{q}{\pi}\,h
\end{equation}
is conserved. Thus the anomaly ties the axial charge to the position of the particle on the covering line. A large gauge transformation $h\to h+2\pi$ shifts $\tilde Q_A$ by $-2q$, and hence $\eu^{\iu\alpha\tilde Q_A}$ is a well-defined operator only for $2q\alpha\in2\pi\mathbb{Z}$, which is the $\mathbb{Z}_{2q}$ found above. For any other $\alpha$ it implements the equivalence: $\varphi\to\varphi+2\alpha$, $\theta\to\theta-2q\alpha$ between two different members of the family: it is an interface between theories and not an operator in one of them. These global data are invisible to the local equations of the bulk model which we construct next, and will have to be specified separately in Section~\ref{sec:photon}.

\section{A compact Maxwell--BF model in \texorpdfstring{$\AdS_3$}{AdS3}}\label{sec:model}

We now construct the bulk theory. The guiding principle, as in \cite{Das:2022auy}, is to start from a bulk action whose gauge symmetries realise the desired pattern of non-conservation with the right-hand side treated as a background field, then to perform the bulk operation which makes that field dynamical on the boundary, and only then to pass to the variables in which the wave equations are simplest. 

Throughout we use Lorentzian signature $(-,+,+)$, bulk orientation $dr\wedge dt\wedge dx$ with $r$ increasing towards the boundary, and boundary orientation $dt\wedge dx$. In three dimensions $\star^2=-1$ on one- and two-forms. Bulk indices are $M,N,\ldots$ and boundary indices are $i,j\in\{t,x\}$; the letter $\nu$ is reserved for the bulk mass. The $\AdS$ radius is set to one.

\subsection{Parent action and dualisation}\label{sec:parent}

Let us introduce two compact bulk connections, an axial one $A$ and a vector one $V$, with field strengths $G\equiv dA$ and $F\equiv dV$, and consider the action:
\begin{equation}\label{eq:Spre}
S_{\text{pre}}=-\frac{1}{2g_A^2}\int G\wedge\star G-\frac{1}{2g_V^2}\int F\wedge\star F-\frac{K}{2\pi}\int A\wedge F\,.
\end{equation}
This is the three-dimensional counterpart of the five-dimensional action of \cite{Das:2022auy}, in which the mixed Chern--Simons term $A\wedge F\wedge F$ is replaced by the BF term $A\wedge F$. The replacement is what a magnetic flux does. Under $F\to F+B\,dy\wedge dz$, and for fields which are homogeneous in the $(y,z)$ plane, one has $A\wedge F\wedge F\to2B\,A\wedge F\wedge dy\wedge dz$ exactly, so that the BF level is the Chern--Simons level times the flux, in accordance with Section~\ref{sec:LLL}. For independently compact connections the BF level $K$ is an integer; matching Eq.~\eqref{eq:anomaly} will require $|K|=2q$, and we shall write $K=2q$ for definiteness. The couplings $g_A$ and $g_V$ are continuous and set the local kinetic scales. Under $A\to A+d\Lambda$ the action changes by a boundary term:
\begin{equation}\label{eq:gaugevar}
\delta_\Lambda S_{\text{pre}}=-\frac{K}{2\pi}\int_{\partial\mathcal{M}}\Lambda\,F\,,
\end{equation}
which is the bulk origin of the anomalous Ward identity. Note, however, that this identity has the electric field of the source $V$ on its right-hand side, as for a 't Hooft anomaly. To interpret it as a dynamical boundary operator the boundary value of $V$ must be integrated over.

In \cite{Das:2022auy} it was argued that the bulk operation equivalent to gauging the vector symmetry on the boundary is a bulk Poincar\'e dualisation of $V$; see also \cite{Witten:2003ya,Hofman:2017vwr,DeWolfe:2020uzb}. In five dimensions this replaces $V$ by a two-form, which is dual to the two-form current of the magnetic one-form symmetry. In three dimensions the dual of a one-form potential is a scalar, which is dual to the scalar current $\jm$ of the $(-1)$-form symmetry. To dualise $V$, we treat $F$ as an independent two-form and introduce a compact scalar $\thc\sim\thc+2\pi$ as a Lagrange multiplier for the Bianchi identity:
\begin{equation}\label{eq:Sparent}
S_{\text{parent}}=-\frac{1}{2g_A^2}\int G\wedge\star G-\frac{1}{2g_V^2}\int F\wedge\star F+\frac{1}{2\pi}\int H_c\wedge F\,,\qquad H_c\equiv d\thc-KA\,.
\end{equation}
The $\thc$ equation imposes $dF=0$, so that $F=dV$ locally, and the $d\thc\wedge dV$ term is a total derivative; this returns Eq.~\eqref{eq:Spre}. Alternatively, the $F$ equation is algebraic:
\begin{equation}\label{eq:Fsaddle}
\star F=\frac{g_V^2}{2\pi}H_c\,,\qquad F=-\frac{g_V^2}{2\pi}\star H_c\,,
\end{equation}
where the minus sign comes from $\star^2=-1$. Substituting, the Maxwell term contributes $+\frac{g_V^2}{8\pi^2}\int H_c\wedge\star H_c$ and the coupling contributes $-\frac{g_V^2}{4\pi^2}\int H_c\wedge\star H_c$. Hence we obtain the dual action:
\begin{equation}\label{eq:Sdual}
S_{\text{dual}}=-\frac{1}{2g_A^2}\int G\wedge\star G-\frac{g_V^2}{8\pi^2}\int H_c\wedge\star H_c\,,
\end{equation}
with the correct sign for a scalar kinetic term. This is a St\"uckelberg theory, of the kind which realises an anomalous non-conservation in holography \cite{Klebanov:2002gr,Jimenez-Alba:2014iia,Jimenez-Alba:2015awa}: it is invariant under $A\to A+d\Lambda$, $\thc\to\thc+K\Lambda$. Let us compare with five dimensions. There, off-shell gauge invariance of the parent action required a second multiplier, a scalar $\phi_0$, so that the axial field entered only through the gauge-invariant combination $A-d\phi_0$. Here a single multiplier does both jobs: $\thc$ enforces the Bianchi identity and is at the same time the St\"uckelberg field. 

We now discuss the boundary term. The identity:
\begin{equation}\label{eq:bdyidentity}
\int_{\mathcal{M}}d\thc\wedge F=\int_{\partial\mathcal{M}}\thc\,F-\int_{\mathcal{M}}\thc\,dF
\end{equation}
shows what is lost if one varies the multiplier and immediately writes $F=dV$. The bulk term only establishes local equivalence. The boundary term changes which boundary variable is held fixed, that is, it implements a boundary Legendre transform, and the compact sum over bundles fixes the integral fluxes. Flat connections are not determined by $F$ at all. Two actions can therefore share all of their bulk equations and still define different boundary response functions. The importance of such choices for Maxwell and Maxwell--Chern--Simons theory in $\AdS_3$ is well known \cite{Andrade:2011sx,Chang:2014jna,Jensen:2010em,Faulkner:2012gt}, and the choice of which boundary variable is fixed decides which higher-form symmetry the boundary theory carries \cite{Hofman:2017vwr}. In particular, holding $\thc$ fixed at the boundary is the ensemble in which the boundary value of $V$ is integrated over, which is the statement of \cite{Das:2022auy} that dualisation in the bulk is gauging on the boundary. We make this precise in Section~\ref{sec:photon}.

Let us also record the relation to Maxwell--Chern--Simons theory. After canonically normalising both Maxwell fields, $\hat A\equiv A/g_A$ and $\hat V\equiv V/g_V$, the combinations $C_\pm\equiv(\hat A\pm\hat V)/\sqrt2$ turn the BF term into two Chern--Simons terms of opposite sign, up to a boundary term. Locally the theory is therefore a pair of Maxwell--Chern--Simons sectors of opposite topological mass, which together supply the two degrees of freedom of a Proca field of mass $\nu$, and the local spectrum is that of \cite{Andrade:2011sx,Chang:2014jna}. This rewriting is, however, only local. The fields $C_\pm$ are not themselves compact connections: a Wilson line with integer charges $(n,m)$ under $(A,V)$ has the charges $(ng_A\pm mg_V)/\sqrt2$ under $C_\pm$, which are not integers, and the quantised fluxes of $A$ and $V$ do not become independently quantised fluxes of $C_+$ and $C_-$. Hence the two Maxwell--Chern--Simons sectors reproduce the local equations and the spectrum, whereas global questions, such as which fluxes and holonomies are summed over, must be answered in the original variables $A$ and $V$.

\subsection{Canonical variables and the meaning of a small mass}\label{sec:canonical}

For solving the wave equations it is convenient to define the canonical fields and couplings:
\begin{equation}\label{eq:canonical}
A_{\text{can}}\equiv\frac{A}{g_A}\,,\qquad\vartheta\equiv\frac{g_V}{2\pi}\thc\,,\qquad q_A\equiv2\kappa\equiv\frac{Kg_Ag_V}{2\pi}\,,\qquad\nu\equiv|q_A|\,.
\end{equation}
Dropping the label on $A_{\text{can}}$, the action in Eq.~\eqref{eq:Sdual} becomes \footnote{The symbol $q_A$ is a canonical coupling and must not be confused with the integer charge $q$.}:
\begin{equation}\label{eq:Scan}
S=\int d^3x\sqrt{-g}\,\Big[-\frac14G_{MN}G^{MN}-\frac12H_MH^M\Big]\,,\qquad H\equiv d\vartheta-q_AA\,.
\end{equation}
Restoring the $\AdS$ radius $L_{\AdS}$, we have $\nu=L_{\AdS}|K|g_Ag_V/2\pi$. The mass $\nu$ is the counterpart of the combination of anomaly coefficient and background magnetic field which sets the mass term of the axial field in \cite{Das:2022auy}; here it is constant, and it is small when the kinetic couplings are small.

Note that there are two ways of taking $\nu\to0$ at fixed $K$. Since $\thc$ has period $2\pi$, the canonical scalar has period $g_V$. Taking $\nu\to0$ by sending $g_V\to0$ shrinks this period at the same time, whereas sending $g_A\to0$ at fixed $g_V$ leaves it unchanged and instead makes $A$ weakly coupled. Either way, this is how a parametrically weak non-conservation is compatible with integer anomaly data; the microscopic anomaly itself is not varied. The two paths are physically different, and we shall see in Sections~\ref{sec:photon} and~\ref{sec:kubo} that compactly normalised observables can depend on which one is taken.

For $q_A\neq0$ let us define the gauge-invariant massive field:
\begin{equation}\label{eq:Bdef}
B\equiv A-d\varphi_{\text{S}}\,,\qquad\varphi_{\text{S}}\equiv\frac{\vartheta}{q_A}\,,\qquad H=-q_AB\,.
\end{equation}
This plays the role of the field $E_M=A_M-\partial_M\phi_0$ of \cite{Das:2022auy}; we avoid the letter $E$, which denotes the electric field. The equations of motion are:
\begin{equation}\label{eq:proca}
\nabla_NG^{NM}=\nu^2B^M\,,\qquad\nabla_MB^M=0\,,\qquad G=dB\,,
\end{equation}
the second following either from the scalar equation or from the divergence of the first. Thus, locally, the propagating system is precisely a Proca field of mass $\nu$. The absence of a bulk gauge symmetry for $B$ is dual to the fact that the non-conservation of the axial current is given by a dynamical operator which cannot be turned off.

\subsection{The holographic dictionary and the renormalised Ward identity}\label{sec:dictionary}

The on-shell variation of the action in Eq.~\eqref{eq:Scan} at a radial surface $r=R$ is:
\begin{equation}\label{eq:onshellvar}
\delta S_{\text{on}}=\int_{r=R}d^2x\,\Big[-\sqrt{-g}\,G^{ri}\,\delta A_i-\sqrt{-g}\,H^r\,\delta\vartheta\Big]\,,
\end{equation}
so that the radial canonical momenta are:
\begin{equation}\label{eq:momenta}
\pi^i_A\equiv-\sqrt{-g}\,G^{ri}\,,\qquad\pi_\vartheta\equiv-\sqrt{-g}\,H^r=q_A\sqrt{-g}\,B^r\,.
\end{equation}
The radial component of Eq.~\eqref{eq:proca} gives:
\begin{equation}\label{eq:radialconstraint}
\partial_i\pi^i_A=\sqrt{-g}\,\nabla_NG^{Nr}=\nu^2\sqrt{-g}\,B^r=q_A\,\pi_\vartheta\,.
\end{equation}
In ordinary holography this component of the Maxwell equations is the radial constraint which enforces current conservation; here, exactly as in \cite{Das:2022auy}, it instead relates the divergence of the current to the momentum of the dual field. In our orientation, $\varepsilon_{rtx}=+\sqrt{-g}$, the duality in Eq.~\eqref{eq:Fsaddle} gives $-\sqrt{-g}\,H^r=F_{tx}$ in canonical units: the scalar momentum is the electric flux of the dual Maxwell field. The correct sign of the scalar response is therefore $\cO\leftrightarrow-\sqrt{-g}\,H^r$.

Renormalised operators are defined by varying the renormalised action with respect to renormalised sources \cite{deHaro:2000vlm,Skenderis:2002wp}. In a scheme preserving the St\"uckelberg source transformation $\delta a_i=\partial_i\lambda$, $\delta\vartheta_{(0)}=q_A\lambda$, Eq.~\eqref{eq:radialconstraint} becomes:
\begin{equation}\label{eq:ward}
\partial_i\langle j^i_A\rangle=q_A\langle\cO\rangle\,,\qquad\cO\equiv\frac{\delta S_{\text{ren}}}{\delta\vartheta_{(0)}}\,,
\end{equation}
up to contact terms when differentiated with respect to sources. In compact normalisation the scalar operator is $\cO_{\thc}=(g_V/2\pi)\cO$, the axial current is rescaled by $1/g_A$, and the identity becomes $\partial_ij^i_A=K\cO_{\thc}$. This is the holographic form of Eq.~\eqref{eq:anomaly}, with $\cO_{\thc}$ in the place of $\jm$.

To see the normalisation of the vector operator, let us consider non-integer $\nu$ and write the asymptotic solution as:
\begin{equation}\label{eq:falloffs}
B_i=r^{\nu}\big(a_i+\ldots\big)+r^{-\nu}\big(b_i+\ldots\big)\,.
\end{equation}
For $0<\nu<1$ no derivative counterterms are needed, and with $S_{\text{ct}}=\frac{\nu}{2}\int_{r=R}\sqrt{-\gamma}\,B_iB^i$ one finds for the spatial component $\pi^x_A=-\nu r^\nu a_x+\nu r^{-\nu}b_x+\ldots$, while the counterterm contributes $\nu r^\nu a_x+\nu r^{-\nu}b_x$. Multiplying the finite total by $\delta B_x=r^\nu\delta a_x$, and noting that the terms which have been dropped are of order $R^{2\nu-2}$ and vanish as the cutoff is removed, gives:
\begin{equation}\label{eq:onepoint}
\langle j^i_A\rangle=2\nu\,b^i\,,\qquad\Delta_A=1+\nu\,,\qquad\Delta_{\cO}=2+\nu\,,
\end{equation}
where the index is raised with the flat boundary metric, and $\Delta_A$ and $\Delta_{\cO}$ are the scaling dimensions of $j_A$ and $\cO$ \cite{Mueck:1998iz}. Thus, for $0<\nu<1$ the one-point function has no further local contribution. Note that the factor is $2\nu$, not $\nu$; for other non-integer $\nu$ the additional derivative counterterms remove the new divergences and leave this coefficient unchanged. The operator $\cO$ is the divergence descendant of $j_A$, and the Ward identity alone does not identify this conformal theory with the Schwinger model.

Let us pause to compare the falloffs with those of \cite{Das:2022auy}. There the two-form field has a logarithmic falloff, because the double-trace operator built from the two-form current is marginal in four dimensions. In two dimensions the logarithm moves to the axial sector: the current $j_A$ has dimension $1+\nu$, so that its double-trace operator has dimension $2+2\nu$ and becomes marginal as $\nu\to0$, where the two falloffs in Eq.~\eqref{eq:falloffs} coalesce into a constant and a logarithm; the scalar operator has dimension $2+\nu$ and its double-trace operator is irrelevant. The logarithm which controlled the photon sector in four dimensions will therefore reappear here in the axial sector, as $\lc=\log(\rc/\rh)$, and the Maxwell coupling of the boundary photon will instead be power-law suppressed.

\section{Asymptotic response at finite temperature: a review}\label{sec:asymptotic}

In this section we solve the model with the standard asymptotic boundary conditions, in which the coefficient $a_i$ in Eq.~\eqref{eq:falloffs} is the source. The section is a review in our conventions. The quasinormal frequencies of a massive vector field on the BTZ black hole were obtained in \cite{Birmingham:2001pj} (see also \cite{Cardoso:2001hn}), and the thermal correlators of the equivalent Maxwell--Chern--Simons system in \cite{Chang:2014jna}; the linear rate in Eq.~\eqref{eq:slowasym} below is the lowest of the frequencies $-4\pi\iu T(n+h)$ of \cite{Birmingham:2001pj}, with $n=0$ and $h=\nu/2$. What we add is the normalisation required by the renormalised Ward identity and the behaviour of the slow pole in the massless limit, which are needed for the comparison with the finite wall in Section~\ref{sec:wall}.

\subsection{The homogeneous BTZ problem}\label{sec:BTZ}

We now place the system on the planar BTZ black hole \cite{Banados:1992wn}:
\begin{equation}\label{eq:BTZ}
ds^2=-r^2f(r)\,dt^2+\frac{dr^2}{r^2f(r)}+r^2dx^2\,,\qquad f\equiv1-\frac{\rh^2}{r^2}\,,\qquad T=\frac{\rh}{2\pi}\,,
\end{equation}
and work at zero spatial momentum with time dependence $\eu^{-\iu\omega t}$. The metric is held fixed throughout. For the linear response which we compute this involves no approximation: the massive field $B$ vanishes in the background, so that the stress tensor of its fluctuations is quadratic in them and the backreaction on the geometry first appears at second order. The transverse field $B_x$ obeys:
\begin{equation}\label{eq:radial}
(rfB_x')'+\Big(\frac{\omega^2}{r^3f}-\frac{\nu^2}{r}\Big)B_x=0\,,
\end{equation}
where a prime denotes a derivative with respect to $r$. The density channel must be checked separately, since agreement of the transverse spectrum would not by itself establish anything about density relaxation. Let us define the radial electric field $G_{rt}=B_t'+\iu\omega B_r$ and the density master field $W\equiv rG_{rt}$. The $t$ and $r$ components of Eq.~\eqref{eq:proca} give $W'=\nu^2B_t/(rf)$ and $-\iu\omega G_{rt}=\nu^2r^2fB_r$, so that:
\begin{equation}\label{eq:reconstruct}
B_t=\frac{rf}{\nu^2}\,W'\,,\qquad B_r=-\frac{\iu\omega}{\nu^2r^3f}\,W\,.
\end{equation}
Inserting these into $W=r(B_t'+\iu\omega B_r)$ shows that $W$ obeys the same equation as $B_x$, Eq.~\eqref{eq:radial}. This is valid for $\nu\neq0$; the division by $\nu^2$ cannot be retained at the Maxwell point. Let us write the two falloffs of the master field as $W=w_+r^\nu+w_-r^{-\nu}+\ldots$, with constant coefficients $w_\pm$. Eq.~\eqref{eq:reconstruct} then gives $a_t=w_+/\nu$ and $b_t=-w_-/\nu$ for the coefficients of $B_t$ in Eq.~\eqref{eq:falloffs}, so that the ratio $b_t/a_t$ of the density channel and the ratio $b_x/a_x$ of the transverse channel differ by a sign.

In terms of $y\equiv\rh^2/r^2$ and $\hat\omega\equiv\omega/\rh$, the equation obeyed by both $B_x$ and $W$ becomes, written for $B_x$:
\begin{equation}\label{eq:radialy}
y(1-y)\,\partial_y^2B_x+(1-2y)\,\partial_yB_x+\Big[\frac{\hat\omega^2}{4(1-y)}-\frac{\nu^2}{4y}\Big]B_x=0\,,
\end{equation}
with exponents $\pm\nu/2$ at the boundary, $y=0$, and $\pm\iu\hat\omega/2$ at the horizon, $y=1$. The solution which is ingoing at the horizon, which we denote by $B_x^{\text{in}}$, is:
\begin{equation}\label{eq:ingoing}
B_x^{\text{in}}=y^{\nu/2}(1-y)^{-\iu\hat\omega/2}\,\Fhyp\big(a_\omega,a_\omega+1;c_\omega;1-y\big)\,,\qquad a_\omega\equiv\frac{\nu-\iu\hat\omega}{2}\,,\quad c_\omega\equiv1-\iu\hat\omega\,.
\end{equation}
Re-expanding the hypergeometric function about the boundary, $y=0$, gives $B_x^{\text{in}}=\mathcal{A}(\omega)\,y^{-\nu/2}+\mathcal{B}(\omega)\,y^{\nu/2}+\ldots$ with:
\begin{equation}\label{eq:connection}
\mathcal{A}(\omega)=\frac{\Gamma(1-\iu\hat\omega)\Gamma(\nu)}{\Gamma(a_\omega)\Gamma(a_\omega+1)}\,,\qquad\mathcal{B}(\omega)=\frac{\Gamma(1-\iu\hat\omega)\Gamma(-\nu)}{\Gamma(a_\omega-\nu)\Gamma(a_\omega+1-\nu)}\,.
\end{equation}
These are first derived for non-integer $\nu$ and non-resonant horizon parameters; elsewhere the retarded answer is defined by meromorphic continuation from the upper half-plane \cite{Son:2002sd,Kovtun:2005ev}. Since $y^{\mp\nu/2}=r^{\pm\nu}\rh^{\mp\nu}$, the coefficients of the two falloffs in Eq.~\eqref{eq:falloffs} are $a_x=\rh^{-\nu}\mathcal{A}$ and $b_x=\rh^{\nu}\mathcal{B}$, and their ratio is:
\begin{equation}\label{eq:Rnu}
R_\nu(\omega)\equiv\frac{b_x}{a_x}=\rh^{2\nu}\,\frac{\mathcal{B}(\omega)}{\mathcal{A}(\omega)}=\rh^{2\nu}\,\frac{\Gamma(-\nu)}{\Gamma(\nu)}\,\frac{\Gamma(a_\omega)\Gamma(a_\omega+1)}{\Gamma(a_\omega-\nu)\Gamma(a_\omega+1-\nu)}\,.
\end{equation}
We distinguish the variational response $\cK^{ij}\equiv\delta\langle j^i_A\rangle/\delta a_j$ from the retarded commutator $G^R_{ij}$: with the Lorentzian source term $+\int a_ij^i_A$, linear response gives $G^R=-\cK$. Using Eq.~\eqref{eq:onepoint} together with the relative sign between the two channels, we obtain:
\begin{equation}\label{eq:KBTZ}
\cK_{tt}=\cK_{xx}=2\nu R_\nu(\omega)\,,\qquad G^R_{tt}=G^R_{xx}=-2\nu R_\nu(\omega)+\text{contact terms}\,.
\end{equation}
Writing $a_\omega=z+\nu/2$ with $z\equiv-\iu\omega/(2\rh)$, Eq.~\eqref{eq:Rnu} is the zero-momentum limit of the thermal correlator of a vector with conformal weights $(h,\bar h)=(1+\frac{\nu}{2},\frac{\nu}{2})$, in agreement with \cite{Chang:2014jna,Birmingham:2001pj}.

\subsection{Pole structure}\label{sec:poles}

We now analyse the poles of Eq.~\eqref{eq:Rnu} -- which occur at $\omega=-\iu\rh(\nu+2n)$ and $\omega=-\iu\rh(\nu+2+2n)$, with $n\geq0$. These are not two disjoint towers, since the second coincides with the first shifted by one. Indeed, we can write:
\begin{equation}\label{eq:Rnuz}
R_\nu=\rh^{2\nu}\,\frac{\Gamma(-\nu)}{\Gamma(\nu)}\,\frac{z+\nu/2}{z-\nu/2}\,\Big[\frac{\Gamma(z+\nu/2)}{\Gamma(z-\nu/2)}\Big]^2\,.
\end{equation}
It follows that, for generic non-integer $\nu$, the pole at $\omega_0\equiv-\iu\rh\nu$ is simple, while $\omega_n=-\iu\rh(\nu+2n)$ with $n\geq1$ are double poles; at non-zero momentum these split into the two helicity towers $\omega=\pm k-4\pi\iu T(n+h)$ and $\omega=\mp k-4\pi\iu T(n+\bar h)$. Near the lowest pole, using $\Gamma(\nu)\Gamma(1-\nu)=\pi/\sin\pi\nu$, we find:
\begin{equation}\label{eq:residue}
R_\nu\simeq\frac{2\iu\,\rh^{2\nu+1}\sin\pi\nu}{\pi(\omega-\omega_0)}\,,\qquad\Res_{\omega=\omega_0}G^R_{tt}=-\frac{4\iu\nu\,\rh^{2\nu+1}\sin\pi\nu}{\pi}\,.
\end{equation}
The lowest decay rate is therefore:
\begin{equation}\label{eq:slowasym}
\Gamma_{\text{slow}}=\rh\nu=2\pi T\nu\,,
\end{equation}
an exact result for the stated boundary condition, first obtained in \cite{Birmingham:2001pj}. Note that it is linear in $\nu$, and hence in the anomaly coefficient, unlike the hydrodynamic rate in Eq.~\eqref{eq:hydrorate}.

Two limits are exceptional. At integer $\nu$ the two asymptotic series resonate and the near-boundary solution contains logarithms. After the corresponding subtraction all poles are simple and sit at $\omega=-\iu\rh(\nu+2n)$ with $n\geq1$: the nominal lowest pole cancels, in accordance with Eq.~\eqref{eq:residue}, whose residue vanishes at integer $\nu$. The second limit is the massless one. The statement $\omega_0\to0$ as $\nu\to0$ does not by itself establish a conserved charge of finite weight. From Eq.~\eqref{eq:residue} the residue vanishes as $-4\iu\rh\nu^2$, and for $\omega=\bigo(\nu\rh)$ we have:
\begin{equation}\label{eq:massless}
R_\nu\simeq\frac{\nu+\iu\omega/\rh}{\nu-\iu\omega/\rh}\,,\qquad G^R_{tt}\simeq2\nu-\frac{4\nu^2\rh}{\nu\rh-\iu\omega}\,.
\end{equation}
There is also a change of asymptotic basis, $a\,r^\nu+b\,r^{-\nu}=(a+b)+\nu(a-b)\log r+\bigo(\nu^2)$: at $\nu=0$ it is the constant and the logarithmic coefficient of the Maxwell field, and not $a$ and $b$ separately, which define a useful variational problem. Which coefficient is held fixed, and whether a boundary kinetic term is present, must then be specified afresh \cite{Andrade:2011sx,Jensen:2010em} -- the logarithm is the familiar marginal running of the boundary current coupling for Maxwell theory in $\AdS_3$ \cite{Faulkner:2012gt,Hofman:2017vwr}, which is the counterpart of the logarithmic running of the photon coupling in \cite{Das:2022auy}.

This last observation serves as the main point for the rest of the paper. The asymptotic rate $\rh\nu$ is non-analytic in the bulk mass squared, and its residue vanishes as $\nu\to0$. We now show that a wall at finite radius changes both features, and restores the hydrodynamic form of the rate.

\section{A finite radial wall and a marginal crossover}\label{sec:wall}

\begin{figure}[t]
\centering
\begin{tikzpicture}[>=Stealth, font=\small]
  \draw[thick] (0,0) -- (12.2,0);
  \draw[thick, dashed] (12.2,0) -- (13.2,0);
  \draw[very thick] (0,-0.9) -- (0,1.5);
  \node[below] at (0,-0.9) {$\rh$};
  \node[above, align=center] at (0,1.5) {horizon};
  \draw[very thick, red!50!black] (6,-0.9) -- (6,1.5);
  \node[below] at (6,-0.9) {$\rc$};
  \draw[very thick, blue!50!black] (12.2,-0.9) -- (12.2,1.5);
  \node[below] at (12.2,-0.9) {$R\ (\to\infty)$};
  \draw[->, decorate, decoration={snake, amplitude=1.2pt, segment length=7pt}] (1.6,0.75) -- (0.15,0.75);
  \node[above] at (0.95,0.85) {ingoing};
  \node[align=center] at (3.2,0.55) {exact BTZ solution};
  \node[align=center] at (3.2,-0.5) {$W(r)$,\ \ $Y= rfW'/W$};
  \node[align=center] at (9.1,0.55) {shell $(\rc,R)$:};
  \node[align=center] at (9.1,-0.5) {transfer matrix $\mathsf{T}(R,\rc)$};
  \node[align=center, red!50!black] at (6,2.0) {wall data: $B_{t,c}+\lambda W_c$};
  \node[align=center, blue!50!black] at (11.4,2.0) {UV data: $\mu_R=B_{t,R}+\lambda_RW_R$};
\end{tikzpicture}
\caption{The radial problem studied in Sections~\ref{sec:wall} and~\ref{sec:shell}. The density source and response are the radial canonical pair $(B_t,W)$. A family of wall problems imposes data at $\rc$; a fixed ultraviolet theory imposes data at $R$ and is represented at $\rc$ only after the shell has been integrated out.}
\label{fig:radial}
\end{figure}
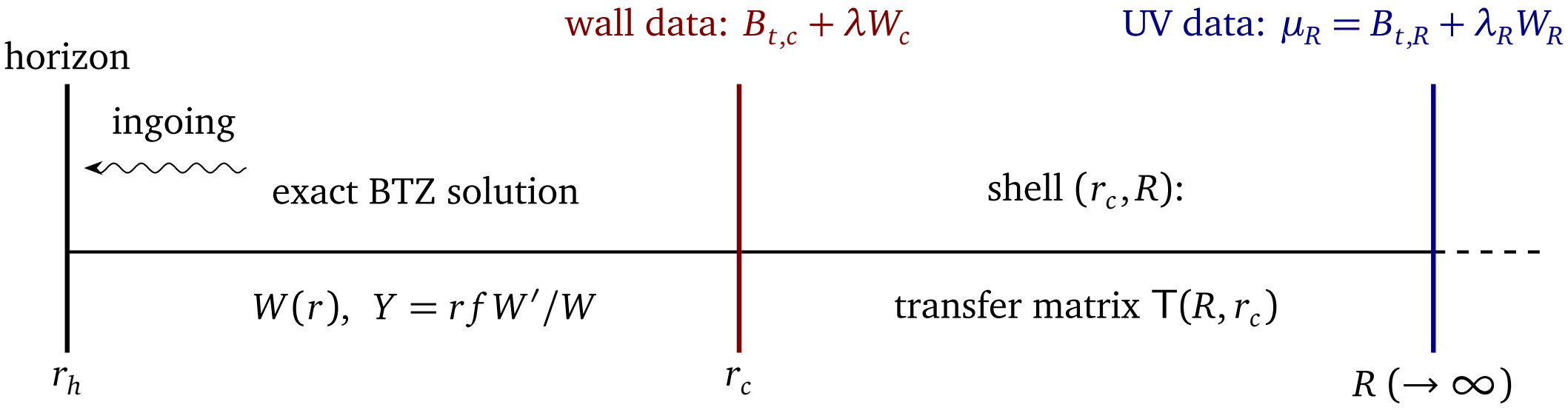

We now consider the homogeneous density response defined at a finite radius $r=\rc$ outside the horizon. There are several reasons to do so. First, in \cite{Das:2022auy} the boundary conditions were imposed on a cutoff surface, because the logarithmic falloff of the marginal sector does not allow the cutoff to be removed at fixed coupling; we have seen at the end of Section~\ref{sec:dictionary} that in two dimensions the marginal sector is the axial one. Second, a finite wall is the simplest way of attaching a non-conformal UV to the thermal IR; finite-cutoff anomalous transport has been studied in higher dimensions in \cite{Bai:2012ci}, and the cutoff dependence of a weak relaxation rate in \cite{Khimphun:2017bac}. Third, the $\nu\to0$ limit of the asymptotic problem is singular, as we have just seen, while at a finite wall the two radial falloffs $r^{\pm\nu}$ are never separated. Fourth, in the realisation of Section~\ref{sec:LLL} the wall has a direct meaning: it is the radius at which the BTZ region of the magnetic brane ends, and $\lc$ is the logarithm of the ratio of the Landau scale to the temperature, Eq.~\eqref{eq:lcLLL}. We shall find that the wall changes the scaling of the slow pole from linear to quadratic in $\nu$, and that the two regimes are joined by a non-uniform limit. Throughout this section the wall problem is a specified boundary-value problem for the massive bulk sector; its relation to a fixed ultraviolet theory is the subject of Section~\ref{sec:shell}, and the effect of integrating the boundary photon that of Section~\ref{sec:photon}. The radial problem is sketched in Figure~\ref{fig:radial}.

\subsection{Source, density and the wall determinant}\label{sec:walldet}

We work in the BTZ background of Eq.~\eqref{eq:BTZ}, restrict the bulk to $\rh<r\leq\rc$, and keep the canonical action in Eq.~\eqref{eq:Scan} written in terms of $B$. Here and below a subscript $c$ denotes the value of a quantity at the wall, so that $B_{t,c}\equiv B_t(\rc)$, $W_c\equiv W(\rc)$ and $f_c\equiv f(\rc)$~\footnote{The compact scalar $\thc$ and its field strength $H_c$ of Section~\ref{sec:parent} are the exceptions: there the subscript stands for compact.}. At zero spatial momentum, $k=0$, the on-shell variation in the density channel is:
\begin{equation}\label{eq:wallvar}
\delta S\big|_{\rc}=\int dt\,dx\;W_c\,\delta B_{t,c}\,,
\end{equation}
so that the source is $\mu\equiv B_{t,c}$ and its conjugate density is $n\equiv W_c$. At a finite wall both are finite and no asymptotic subtraction is needed; adding a local wall term defines a different response and will be stated explicitly. By Eq.~\eqref{eq:reconstruct}, homogeneous Dirichlet data mean:
\begin{equation}\label{eq:neumannW}
B_{t,c}=0\quad\Longleftrightarrow\quad(rfW')_c=0\,,
\end{equation}
which is a Neumann condition on the master field. This is where the present analysis departs from the asymptotic one. With asymptotic boundary conditions the quasinormal frequencies of the equivalent Maxwell--Chern--Simons system were found in \cite{Chang:2014jna}; at $k=0$ they reduce to our sequence $-\iu\rh(\nu+2n)$, and no finite radial wall enters there. Note also that, although $W$ and $B_x$ obey the same differential equation, Dirichlet data for $B_x$ would require $B_{x,c}=0$; and hence they refer to different boundary-value problems~\footnote{An observer using the induced wall metric measures $\mu_{\text{wall}}=B_{t,c}/(\rc\sqrt{f_c})$, $n_{\text{wall}}=W_c/\rc$, $\omega_{\text{wall}}=\omega/(\rc\sqrt{f_c})$ and $T_{\text{wall}}=T/(\rc\sqrt{f_c})$, so that ratios such as $\Gamma/T$ are unaffected by the redshift.}.

It is convenient to use the radial logarithmic derivative of $W$ and the logarithmic radius:
\begin{equation}\label{eq:Ydef}
Y\equiv\frac{rfW'}{W}\,,\qquad s\equiv\log\frac{r}{\rh}\,,\qquad\lc\equiv\log\frac{\rc}{\rh}\,,\qquad\gamma\equiv\frac{\iu\omega}{\rh}\,,
\end{equation}
so that a purely damped pole has real positive $\gamma$. Dividing Eq.~\eqref{eq:radial} by $W$ gives the exact Riccati equation:
\begin{equation}\label{eq:riccati}
\frac{dY}{ds}=\nu^2+\frac{\gamma^2\eu^{-2s}-Y^2}{1-\eu^{-2s}}\,,\qquad Y(0)=-\gamma\,,
\end{equation}
where the horizon value follows from the ingoing behaviour $W\sim(r-\rh)^{-\iu\omega/2\rh}$. The retarded density response in the variational convention of Section~\ref{sec:BTZ} is then:
\begin{equation}\label{eq:Kc}
\cK_c(\omega)\equiv\frac{W_c}{B_{t,c}}=\frac{\nu^2}{Y_c}\,,\qquad Y_c\equiv Y(\lc)\,.
\end{equation}
The hypergeometric solution in Eq.~\eqref{eq:ingoing} supplies a closed form. In the present variables $a_\omega=(\nu-\gamma)/2$ and $c_\omega=1-\gamma$, and with $y_c\equiv\eu^{-2\lc}$ we find:
\begin{equation}\label{eq:Ycclosed}
\begin{split}
Y_c=\ &-\nu(1-y_c)-\gamma\,y_c\\
&+2y_c(1-y_c)\,\frac{a_\omega(a_\omega+1)}{c_\omega}\,\frac{\Fhyp(a_\omega+1,a_\omega+2;c_\omega+1;1-y_c)}{\Fhyp(a_\omega,a_\omega+1;c_\omega;1-y_c)}\,.
\end{split}
\end{equation}
A zero of $Y_c$ is a pole of the response provided $W_c\neq0$, and for a non-zero solution at a regular wall $W_c=W'_c=0$ is impossible.

It is useful to allow a mixed boundary condition at the wall, that is, one which fixes a real linear combination of the field and its conjugate momentum:
\begin{equation}\label{eq:robin}
\mu_\lambda\equiv B_{t,c}+\lambda W_c\,,\qquad S_\lambda\equiv S+\frac{\lambda}{2}\int dt\,dx\;W_c^2\,,\qquad\cK_{c,\lambda}=\frac{\nu^2}{Y_c+\lambda\nu^2}=\frac{\cK_c}{1+\lambda\cK_c}\,.
\end{equation}
Since $W_c$ is the density, the added term is a double-trace deformation by the square of the density \cite{Klebanov:1999tb,Witten:2001ua,Berkooz:2002ug,Marolf:2006nd}. It is the counterpart, in the axial sector, of the double-trace coupling of the two-form current in the boundary condition of \cite{Das:2022auy}. Let us write $\mathcal{D}_c(\gamma)\equiv Y_c+\lambda\nu^2$ for the denominator of the response in Eq.~\eqref{eq:robin}. A mode which is ingoing at the horizon and obeys the homogeneous boundary condition $\mu_\lambda=0$ at the wall exists precisely when $\mathcal{D}_c$ vanishes, so that the zeros of $\mathcal{D}_c$ are the poles of the response. We shall call $\mathcal{D}_c$ the {\it wall determinant}: for several coupled fields the same condition would be the vanishing of the determinant of a matrix of wall data, whence the name.

\subsection{The weak-mass pole at a fixed wall}\label{sec:weakmass}

The Riccati form makes the small-mass expansion transparent. Let us take $\lc$ fixed and $\gamma=\bigo(\nu^2)$. To first order the quadratic terms in Eq.~\eqref{eq:riccati} are negligible and $Y=-\gamma+\nu^2s$. At the next order, substituting this back, the would-be horizon singularity cancels before integration:
\begin{equation}\label{eq:cancel}
\frac{\gamma^2\eu^{-2s}-(-\gamma+\nu^2s)^2}{1-\eu^{-2s}}=-\gamma^2+\frac{2\nu^2\gamma s-\nu^4s^2}{1-\eu^{-2s}}\,,
\end{equation}
because of the ingoing value $Y(0)=-\gamma$; neither singular term can be dropped separately. Defining the finite thermal integrals:
\begin{equation}\label{eq:I12}
I_1(\ell)\equiv\int_0^{\ell}\frac{s\,ds}{1-\eu^{-2s}}\,,\qquad I_2(\ell)\equiv\int_0^{\ell}\frac{s^2\,ds}{1-\eu^{-2s}}\,,
\end{equation}
we obtain (with $\varepsilon\equiv\nu^2$):
\begin{equation}\label{eq:Ycweak}
Y_c=-\gamma+\varepsilon\lc-\gamma^2\lc+2\varepsilon\gamma I_1(\lc)-\varepsilon^2I_2(\lc)+\bigo(\varepsilon^3)\,.
\end{equation}
Let $\ell_\lambda\equiv\lc+\lambda>0$. The pole condition $\mathcal{D}_c=0$ then gives the slow rate:
\begin{equation}\label{eq:rateweak}
\frac{\Gamma_{c,\lambda}}{\rh}=\nu^2\ell_\lambda+\nu^4\Big[-\ell_\lambda^2\lc+2\ell_\lambda I_1(\lc)-I_2(\lc)\Big]+\bigo(\nu^6)\,,
\end{equation}
and, at $\gamma=0$, the static susceptibility $\chi_{c,\lambda}=1/\ell_\lambda+\nu^2I_2/\ell_\lambda^2+\bigo(\nu^4)$. To leading order the response is therefore of the Debye form \cite{Debye:1929}, that is, a single relaxation pole:
\begin{equation}\label{eq:debye}
\cK_{c,\lambda}(\omega)\simeq\chi_{c,\lambda}\,\frac{\Gamma_{c,\lambda}}{\Gamma_{c,\lambda}-\iu\omega}\,,\qquad\chi_{c,\lambda}\Gamma_{c,\lambda}=\rh\nu^2+\bigo(\nu^4)\,.
\end{equation}
Since $\nu^2=4\kappa^2$, this means $\Gamma_{c,\lambda}=8\pi T\kappa^2(\lc+\lambda)+\bigo(\kappa^4)$.

Three remarks are in order. First, the second relation in Eq.~\eqref{eq:debye}, $\Gamma_{c,\lambda}=\rh\nu^2/\chi_{c,\lambda}$, has exactly the form of the hydrodynamic rate in Eq.~\eqref{eq:hydrorate}: it is quadratic in the anomaly-induced mass and inversely proportional to the susceptibility. We shall show in Section~\ref{sec:membrane} that the remaining factor $\rh$ is the resistivity of the photon sector, so that the fixed-wall law is the hydrodynamic one. Second, to this order the rate depends on the wall position and on the coupling $\lambda$ only through the combination:
\begin{equation}\label{eq:rstar}
\ell_\lambda=\log\frac{r_\star}{\rh}\,,\qquad r_\star\equiv\rc\,\eu^{\lambda}\,.
\end{equation}
The scale $r_\star$ is the analogue of the RG invariant scale which combines the cutoff and the double-trace coupling in \cite{Das:2022auy,Hofman:2017vwr}, and which appears for Maxwell theory in $\AdS_3$ in \cite{Horowitz:2013mia}; we shall derive it from a Wilsonian flow in Section~\ref{sec:shell}. In the realisation of Section~\ref{sec:LLL} it is $r_\star$, and not $\rc$ and $\lambda$ separately, which the outer geometry determines, and Eq.~\eqref{eq:lcLLL} should be interpreted as a statement about $\log(r_\star/\rh)$. Third, the susceptibility has a direct Maxwell check: at $\nu=0$ and $\omega=0$ the regular solution is $B_t=W\log(r/\rh)$, so that $\chi_c=1/\lc$. This also explains why the $k=0$ response at non-zero frequency vanishes as $\nu\to0$ while the static response stays finite: the limits $\omega\to0$ and $\nu\to0$ do not commute, and the reconstruction in Eq.~\eqref{eq:reconstruct} cannot be used by direct substitution at $\nu=0$.

For Dirichlet data and a distant wall, using the identities: $1/(1-\eu^{-2s})=1+1/(\eu^{2s}-1)$, $\int_0^\infty s\,ds/(\eu^{2s}-1)=\pi^2/24$ and $\int_0^\infty s^2ds/(\eu^{2s}-1)=\zeta(3)/4$, we find:
\begin{equation}\label{eq:ratefar}
\frac{\Gamma_c}{\rh}=\nu^2\lc+\nu^4\Big[-\frac{\lc^3}{3}+\frac{\pi^2\lc}{12}-\frac{\zeta(3)}{4}+\bigo\big(\lc^2\eu^{-2\lc}\big)\Big]+\bigo(\nu^6)\,.
\end{equation}
The term $-\nu^4\lc^3/3$ exhibits the non-uniformity explicitly: small $\nu$ alone does not control the expansion once $\nu\lc\sim\bigo(1)$.

\subsection{The double-scaling limit}\label{sec:doublescaling}

The expansion of Section~\ref{sec:weakmass} is an expansion in $\nu^2$ at a fixed wall. Eq.~\eqref{eq:ratefar} shows that it cannot be uniform in the position of the wall: the term $-\nu^4\lc^3/3$ becomes comparable to the leading term $\nu^2\lc$ once $\nu\lc$ is of order one. To describe a distant wall we therefore need a different expansion, in which $\nu\to0$ with $x=\nu\lc$ held fixed. We proceed in three steps. First, we write the boundary condition at a distant wall as a condition on the two coefficients $\mathcal{A}$ and $\mathcal{B}$ of Eq.~\eqref{eq:connection}. Second, we expand the ratio of these coefficients for small $\nu$. Third, we solve the resulting condition for the rate, order by order in $\nu$.

Let us begin with the first step. Since $W$ obeys the same equation as $B_x$, its ingoing solution is, up to normalisation, the function of Eq.~\eqref{eq:ingoing}. When the wall is deep in the asymptotic region, $y_c=\eu^{-2\lc}\ll1$, this solution is a sum of the two power laws $r^{\pm\nu}$ with the coefficients of Eq.~\eqref{eq:connection}. In terms of the logarithmic radius $s=\log(r/\rh)$ it is given by:
\begin{equation}\label{eq:Wasym}
W\simeq\mathcal{A}\,\eu^{\nu s}+\mathcal{B}\,\eu^{-\nu s}\,,
\end{equation}
up to corrections of relative order $y_c$. In this region $rf\partial_r\simeq\partial_s$, so that the logarithmic derivative of Eq.~\eqref{eq:Ydef} at the wall is $Y_c\simeq\nu(\mathcal{A}\,\eu^{x}-\mathcal{B}\,\eu^{-x})/(\mathcal{A}\,\eu^{x}+\mathcal{B}\,\eu^{-x})$. The pole condition $\mathcal{D}_c=Y_c+\lambda\nu^2=0$ then becomes, after division by $\nu$:
\begin{equation}\label{eq:robinasym}
(1+u)\,\mathcal{A}\,\eu^{x}-(1-u)\,\mathcal{B}\,\eu^{-x}=0\,,\qquad x\equiv\nu\lc\,,\qquad u\equiv\nu\lambda\,.
\end{equation}
Note that for fixed $\nu$ and $\lc\to\infty$ the factor $\eu^{x}$ dominates, and this condition tends to $\mathcal{A}=0$, which is the asymptotic pole condition of Section~\ref{sec:poles}. We take instead the simultaneous limit:
\begin{equation}\label{eq:dslimit}
\nu\to0\,,\qquad x=\nu\lc>0\ \ \text{fixed}\,,\qquad\hg\equiv\frac{\gamma}{\nu}\ \ \text{fixed}\,,
\end{equation}
in which the frequency is measured in units of the asymptotic rate $\rh\nu$ of Eq.~\eqref{eq:slowasym}: a purely damped pole, $\omega=-\iu\Gamma$, has $\hg=\Gamma/(\rh\nu)$.

In the second step we express $\mathcal{A}/\mathcal{B}$ in these variables. In Eq.~\eqref{eq:connection} we now have $a_\omega=\frac{\nu}{2}(1-\hg)$, and the Gamma functions $\Gamma(\pm\nu)$, $\Gamma(a_\omega)$ and $\Gamma(a_\omega-\nu)$ each have a pole as $\nu\to0$. Using $\Gamma(1+z)=z\,\Gamma(z)$ to make these poles explicit, we find:
\begin{equation}\label{eq:ABratio}
\frac{\mathcal{A}}{\mathcal{B}}=\frac{1-\hg}{1+\hg}\;\frac{\Gamma(1+\nu)}{\Gamma(1-\nu)}\,\bigg[\frac{\Gamma\big(1-\frac{\nu}{2}(1+\hg)\big)}{\Gamma\big(1+\frac{\nu}{2}(1-\hg)\big)}\bigg]^2\,.
\end{equation}
The first factor is the whole answer at $\nu=0$. The remaining Gamma functions all have arguments close to one, and they can be expanded with the convergent series:
\begin{equation}\label{eq:loggamma}
\log\Gamma(1+z)=-\gamma_E\,z+\sum_{n\geq2}\frac{(-1)^n\zeta(n)}{n}\,z^n\,,\qquad|z|<1\,,
\end{equation}
where $\gamma_E$ is the Euler--Mascheroni constant. The terms linear in $\nu$, which come with $\gamma_E$, cancel between the three factors, and with $\log[(1-\hg)/(1+\hg)]=-2\artanh\hg$ we obtain:
\begin{equation}\label{eq:Lexp}
\log\frac{\mathcal{A}}{\mathcal{B}}=-2\artanh\hg+\zeta(2)\,\nu^2\hg+\frac{\zeta(3)}{2}\,\nu^3(\hg^2-1)+\frac{\zeta(4)}{4}\,\nu^4\hg(1+\hg^2)+\bigo(\nu^5)\,.
\end{equation}

In the third step we insert Eq.~\eqref{eq:Lexp} into the pole condition. Taking the logarithm of Eq.~\eqref{eq:robinasym} and using $\log[(1+u)/(1-u)]=2\artanh u$, the condition becomes $\log(\mathcal{A}/\mathcal{B})+2x+2\artanh u=0$, which is an equation for $\hg$ alone. At leading order it is given by:
\begin{equation}\label{eq:DSleading}
\artanh\hg=x+\artanh u\equiv X\,,\qquad\text{that is,}\qquad\hg=\tanh X\,.
\end{equation}
Thus, at leading order the coupling of the mixed condition only shifts $x$, and the rate is $\Gamma_{c,\lambda}\simeq\rh\nu\tanh X$. The remaining terms of Eq.~\eqref{eq:Lexp} are small corrections: writing $\hg=\tanh X+\delta\hg$ and expanding $\artanh(\tanh X+\delta\hg)$ in powers of $\delta\hg$, we solve for $\delta\hg$ order by order in $\nu$. Using $\zeta(2)^2=\frac52\zeta(4)$ at fifth order, we find:
\begin{equation}\label{eq:rateDS}
\begin{split}
\frac{\Gamma_{c,\lambda}}{\rh}=\ &\nu\tanh X+\frac{\zeta(2)}{2}\,\nu^3\tanh X\,\sech^2X-\frac{\zeta(3)}{4}\,\nu^4\,\sech^4X\\
&+\frac{3\zeta(4)}{8}\,\nu^5\tanh X\,\sech^2X\,\big(2-3\tanh^2X\big)+\bigo(\nu^6)+\bigo\big(\nu\,\eu^{-2x/\nu}\big)\,.
\end{split}
\end{equation}
The last term accounts for the corrections of relative order $y_c$ dropped in Eq.~\eqref{eq:Wasym}; since $y_c=\eu^{-2x/\nu}$, they are smaller than any power of $\nu$. For Dirichlet data, $u=0$, we have $X=x$ and $\zeta(2)=\pi^2/6$, and the above becomes:
\begin{equation}\label{eq:rateDSdir}
\frac{\Gamma_c}{\rh}=\nu\tanh x+\frac{\pi^2}{12}\,\nu^3\tanh x\,\sech^2x-\frac{\zeta(3)}{4}\,\nu^4\,\sech^4x+\bigo(\nu^5)\,.
\end{equation}
For a mixed condition the leading term can also be written without $X$: by the addition formula for the hyperbolic tangent, $\Gamma_{c,\lambda}/\rh\simeq\nu(\tanh x+\nu\lambda)/(1+\nu\lambda\tanh x)$.

Note that the corrections in Eq.~\eqref{eq:rateDS} are not organised in powers of $\nu^2$, although the radial equation depends only on $\nu^2$: the term of order $\nu^4$ is three orders beyond the leading one. This is allowed because the limit in Eq.~\eqref{eq:dslimit} moves the wall as $\nu$ changes; once $x=\nu\lc$ is restored, every term is even in $\nu$ at fixed $\lc$. Let us check that Eq.~\eqref{eq:rateDSdir} agrees with the fixed-wall result of Section~\ref{sec:weakmass} where both apply. In the overlap region, $x\ll1$, expanding each term of Eq.~\eqref{eq:rateDSdir} in $x=\nu\lc$ gives:
\begin{equation}\label{eq:overlap}
\begin{split}
&\nu\tanh x=\nu^2\lc-\frac{\nu^4\lc^3}{3}+\ldots\,,\qquad\frac{\pi^2}{12}\,\nu^3\tanh x\,\sech^2x=\frac{\pi^2}{12}\,\nu^4\lc+\ldots\,,\\
&-\frac{\zeta(3)}{4}\,\nu^4\,\sech^4x=-\frac{\zeta(3)}{4}\,\nu^4+\ldots\,.
\end{split}
\end{equation}
These are precisely the three terms of order $\nu^4$ in Eq.~\eqref{eq:ratefar}. Thus, the two expansions match term by term. The expansion in Eq.~\eqref{eq:rateDS} is uniform for $x$ in any closed interval inside $(0,\infty)$ and for $0\leq u\leq u_{\max}$ with $u_{\max}<1$.

The leading term in Eq.~\eqref{eq:rateDSdir} displays the two regimes directly:
\begin{equation}\label{eq:regimes}
\Gamma_c\simeq\begin{cases}\rh\nu^2\lc\,,&\nu\lc\ll1\,,\\[2pt] \rh\nu\,,&\nu\lc\gg1\,,\end{cases}\qquad\lim_{\nu\to0}\lim_{\lc\to\infty}\frac{\Gamma_c}{\rh\nu}=1\,,\qquad\lim_{\lc\to\infty}\lim_{\nu\to0}\frac{\Gamma_c}{\rh\nu}=0\,.
\end{equation}
The first regime is the fixed-wall rate of Section~\ref{sec:weakmass}, and the second is the asymptotic rate of Eq.~\eqref{eq:slowasym}. The crossover between them occurs at $\lc\sim1/\nu$, that is, at $\rc/\rh\sim\eu^{1/\nu}$, and the two limits do not commute~\footnote{Both iterated limits of $\Gamma_c$ itself vanish; the non-commutativity is in the normalised rate.}. This is why an expansion at a fixed wall cannot reproduce the linear law term by term. In the language of Section~\ref{sec:hydro}, the hydrodynamic regime is $\nu\lc\ll1$; the linear law is a statement about the opposite regime, in which the anomaly-induced mass has had enough radial distance to separate the two falloffs.

Let us explain why the hyperbolic tangent appears. In the asymptotic region the radial equation reduces to $\partial_s^2W=\nu^2W$, so that the logarithmic derivative $Y$ of Eq.~\eqref{eq:Ydef} reduces to $\partial_sW/W$. It then obeys the first equation below, whose solution between any two points $s_0$ and $s_0+\ell$ of this region is the second:
\begin{equation}\label{eq:Yflow}
\begin{split}
&\partial_sY=\nu^2-Y^2\,,\\
&Y(s_0+\ell)=\nu\,\frac{Y(s_0)+\nu\tanh\nu\ell}{\nu+Y(s_0)\tanh\nu\ell}\,.
\end{split}
\end{equation}
The first equation has two fixed points, $Y=\pm\nu$, one for each falloff, and they merge as $\nu\to0$. The hyperbolic tangent is therefore an expected consequence of coalescing falloffs: the same equation governs the flow of a double-trace coupling near the marginal point and the merger of fixed points \cite{Faulkner:2010jy,Aharony:2015afa,Kaplan:2009kr,Carmi:2026pqm}. What the matching to the horizon supplies is the initial value $Y(s_0)$ as a function of the frequency, the normalisation of the density and all the thermal corrections in Eq.~\eqref{eq:rateDS}.

\subsection{Spectral weight across the crossover}\label{sec:weight}

Note that a decay rate tells us how fast a disturbance disappears; a residue tells us how strongly the chosen source excites it and the chosen operator sees it. Since the rate of the slow pole approaches the asymptotic value $\rh\nu$ as $x\to\infty$, it is natural to ask whether its weight approaches that of the asymptotic pole as well. To answer this, let us compute the full response at leading order in the double-scaling limit.

\begin{figure}[t]
\centering
\includegraphics[width=0.52\textwidth]{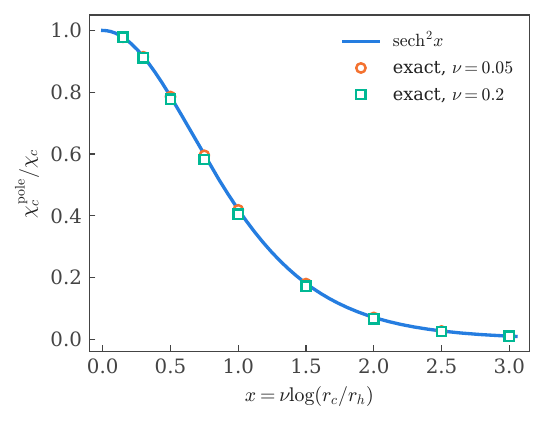}
\caption{Fraction $\chi^{\text{pole}}_c/\chi_c$ of the static susceptibility carried by the slow pole for Dirichlet data, $\lambda=0$, for which the subscript $\lambda$ is dropped. The markers use the exact pole, its residue and the exact static response at finite $\nu$; the curve is the leading double-scaling prediction $\sech^2x$.}
\label{fig:weight}
\end{figure}

At leading order Eq.~\eqref{eq:ABratio} gives $\mathcal{A}/\mathcal{B}=(1-\hg)/(1+\hg)$, so that, by Eq.~\eqref{eq:Wasym}, the ingoing solution at the wall is proportional to $(1-\hg)\,\eu^{x}+(1+\hg)\,\eu^{-x}$. Hence we have:
\begin{equation}\label{eq:WcDS}
W_c\propto\cosh x-\hg\sinh x\,,\qquad Y_c=\nu\,\frac{\tanh x-\hg}{1-\hg\tanh x}+\bigo(\nu^3)\,.
\end{equation}
Inserting this $Y_c$ into the response of Eq.~\eqref{eq:robin}, $\cK_{c,\lambda}=\nu^2/(Y_c+\lambda\nu^2)$, and separating the part which has a pole in $\hg$, we obtain:
\begin{equation}\label{eq:KDS}
\cK_{c,\lambda}=\frac{\nu\tanh x}{1+u\tanh x}+\frac{\nu\,\sech^2x}{(1+u\tanh x)^2}\,\frac{1}{\hg_{\text{pole}}-\hg}+\ldots\,,\qquad\hg_{\text{pole}}\equiv\frac{\tanh x+u}{1+u\tanh x}\,,
\end{equation}
where the dots denote corrections of relative order $\nu^2$. The first term is regular at low frequency, $\hg=\bigo(1)$, and the second is the contribution of the slow pole. The pole sits at $\hg=\hg_{\text{pole}}$, which by the addition formula for the hyperbolic tangent is $\tanh X$, in agreement with Eq.~\eqref{eq:DSleading}; in terms of the frequency it sits at $\omega_*\equiv-\iu\rh\nu\,\hg_{\text{pole}}$. Let us denote by $\chi^{\text{pole}}_{c,\lambda}$ the value at $\omega=0$ of the pole term alone. Setting $\hg=0$ in Eq.~\eqref{eq:KDS}, and taking the residue of its second term, we find the static susceptibility, the residue of the pole and the fraction of the static response which the pole carries:
\begin{equation}\label{eq:weights}
\begin{split}
&\chi_{c,\lambda}=\frac{\nu}{\tanh x+u}+\ldots\,,\qquad\Res_{\omega=\omega_*}\cK_{c,\lambda}=\frac{\iu\rh\nu^2\,\sech^2x}{(1+u\tanh x)^2}+\ldots\,,\\
&\frac{\chi^{\text{pole}}_{c,\lambda}}{\chi_{c,\lambda}}=\frac{\sech^2x}{1+u\tanh x}+\ldots\,.
\end{split}
\end{equation}
Thus, for Dirichlet data the pole carries the whole static response as $x\to0$, where the wall density is nearly conserved, but in general only a fraction $\sech^2x$ of it; Figure~\ref{fig:weight} compares this with the exact pole at finite $\nu$. As $x\to\infty$ the rate approaches the asymptotic value $\rh\nu$, while the weight of the pole vanishes as $4\,\eu^{-2x}$. It follows that the asymptotic limit does not preserve a remnant of the nearly conserved wall density with finite weight.

\subsection{Stability, a critical deformation and critical slowing down}\label{sec:stability}

We now determine for which couplings $\lambda$ the wall problem is stable, that is, for which $\lambda$ the response has no pole in the upper half of the complex $\omega$-plane. Instabilities driven by mixed, or double-trace, boundary conditions are known for scalar fields on BTZ and on $\AdS_4$ black holes, with the condition imposed at the conformal boundary \cite{Dias:2025dti,Kinoshita:2023iad}, and a closed-form kernel for such conditions on BTZ was given in \cite{Wang:2026rhb}. Here the field is the temporal sector of the Proca field, and the condition is imposed at a finite wall. The answer is controlled by a single static solution, which we introduce first.

Let $U(s)$ be the solution of the radial equation at zero frequency which is regular at the horizon, normalised by $U(0)=1$. Setting $\omega=0$ in Eq.~\eqref{eq:radial} and using the variable $s$, it obeys:
\begin{equation}\label{eq:Ustatic}
\partial_s\big(f\,\partial_sU\big)=\nu^2U\,,\qquad U(s)=\eu^{-\nu s}\,\Fhyp\Big(\frac{\nu}{2},1+\frac{\nu}{2};1;1-\eu^{-2s}\Big)\,,\qquad f=1-\eu^{-2s}\,.
\end{equation}
Integrating the first relation from the horizon, where $f$ vanishes, gives $f\,\partial_sU=\nu^2\int_0^sU$, so that $U$ is positive and increasing for all $s>0$. Its logarithmic derivative is the function $Y$ of Eq.~\eqref{eq:Ydef} at zero frequency, and it defines a critical value of the coupling:
\begin{equation}\label{eq:lamcrit}
Y_0\equiv\frac{f\,\partial_sU}{U}\,,\qquad U_c\equiv U(\lc)\,,\qquad\lambda_{\text{crit}}\equiv-\frac{Y_0(\lc)}{\nu^2}\,.
\end{equation}
Since $Y_0(0)=0$ and, by Eq.~\eqref{eq:riccati} at $\gamma=0$, $\partial_sY_0=\nu^2-Y_0^2/f<\nu^2$, we have $0<Y_0(\lc)<\nu^2\lc$, and hence $-\lc<\lambda_{\text{crit}}<0$. At zero frequency Eq.~\eqref{eq:robin} then gives the exact static susceptibility:
\begin{equation}\label{eq:chiexact}
\chi_{c,\lambda}=\frac{1}{\lambda-\lambda_{\text{crit}}}\,,
\end{equation}
valid for all $\nu$ and $\lc$. It is positive precisely when $\lambda>\lambda_{\text{crit}}$, and it diverges as $\lambda\to\lambda_{\text{crit}}$. We now show that $\lambda_{\text{crit}}$ is also the threshold of stability.

Suppose that a mode with $\im\omega>0$ is ingoing at the horizon and obeys the homogeneous mixed boundary condition, $\mu_\lambda=0$, so that $Y_c=-\lambda\nu^2$. Let us multiply the equation obeyed by $W$, Eq.~\eqref{eq:radial}, by the complex conjugate of $W$, which we denote by $\bar W$, and integrate over $s$ from the horizon to the wall. Integrating by parts, the horizon term vanishes because the ingoing solution decays there when $\im\omega>0$, and the wall term is fixed by the boundary condition. The term proportional to $\nu^2|W|^2$ can be absorbed by writing $W$ as $U$ times the ratio $W/U$ and integrating by parts once more, using Eq.~\eqref{eq:Ustatic}. The result is the identity:
\begin{equation}\label{eq:groundstate}
\Big(\frac{\omega}{\rh}\Big)^2\int_0^{\lc}ds\,\frac{\eu^{-2s}}{f}\,|W|^2=\int_0^{\lc}ds\,f\,U^2\,\Big|\partial_s\Big(\frac{W}{U}\Big)\Big|^2+(\lambda-\lambda_{\text{crit}})\,\nu^2|W_c|^2\,.
\end{equation}
Both integrals are non-negative, and we can distinguish two cases:
\begin{enumerate}
\item $\lambda\geq\lambda_{\text{crit}}$. The right-hand side of Eq.~\eqref{eq:groundstate} is non-negative, so that $\omega^2$ would be real and non-negative. This is impossible for $\im\omega>0$, and hence there is no growing mode.
\item $\lambda<\lambda_{\text{crit}}$. Consider a trial function which equals $U$ away from the horizon and is switched off near it, so that the integral on the left-hand side converges. Since $f$ vanishes at the horizon, the switching off can be done slowly enough, over a large range of $\log s$, that the first term on the right-hand side is arbitrarily small; the right-hand side is then negative. The variational principle associated with Eq.~\eqref{eq:groundstate} therefore produces a growing mode, with $\omega$ on the positive imaginary axis. There is at most one such mode: two independent ones would admit a linear combination with $W_c=0$, for which the right-hand side is positive.
\end{enumerate}
Thus, the wall problem is stable for $\lambda\geq\lambda_{\text{crit}}$, and it has exactly one growing homogeneous mode for $\lambda<\lambda_{\text{crit}}$. In terms of the scale in Eq.~\eqref{eq:rstar}, the bound $\lambda_{\text{crit}}>-\lc$ says that the instability sets in before $r_\star$ reaches the horizon.

As $\lambda$ approaches $\lambda_{\text{crit}}$ from above, the static susceptibility diverges and the slow pole approaches the origin. Its position can then be computed in closed form by expanding the ingoing logarithmic derivative in powers of $\gamma$, $Y=Y_0+\gamma\,Y_1+\gamma^2\,Y_2+\bigo(\gamma^3)$. Inserting this into the Riccati equation, Eq.~\eqref{eq:riccati}, with the horizon value $Y(0)=-\gamma$, the terms of order $\gamma$ give $\partial_s(U^2Y_1)=0$ with $Y_1(0)=-1$, so that $Y_1=-U^{-2}$. The terms of order $\gamma^2$ give:
\begin{equation}\label{eq:Y2}
\partial_s\big(U^2Y_2\big)=\frac{\eu^{-2s}U^2-U^{-2}}{1-\eu^{-2s}}\,,\qquad Y_2(0)=0\,.
\end{equation}
Let us write $\delta\lambda\equiv\lambda-\lambda_{\text{crit}}$. With Eq.~\eqref{eq:lamcrit}, the pole condition $Y_c+\lambda\nu^2=0$ becomes $\nu^2\,\delta\lambda=\gamma\,U_c^{-2}-\gamma^2\,Y_2(\lc)+\bigo(\gamma^3)$. Solving for $\gamma=\Gamma_{c,\lambda}/\rh$ and integrating Eq.~\eqref{eq:Y2} to the wall, we obtain:
\begin{equation}\label{eq:critslow}
\begin{split}
\frac{\Gamma_{c,\lambda}}{\rh}&=\nu^2U_c^2\,\delta\lambda+I_{\text{crit}}\,\nu^4U_c^4\,(\delta\lambda)^2+\bigo\big(\delta\lambda^3\big)\,,\\
I_{\text{crit}}&\equiv U_c^2\,Y_2(\lc)=\int_0^{\lc}ds\,\frac{\eu^{-2s}U^2-U^{-2}}{1-\eu^{-2s}}\,.
\end{split}
\end{equation}
Together with Eq.~\eqref{eq:chiexact}, the leading term gives $\chi_{c,\lambda}\Gamma_{c,\lambda}=\rh\nu^2U_c^2+\bigo(\delta\lambda)$. Thus, as $\lambda\to\lambda_{\text{crit}}$ the rate vanishes while the static susceptibility diverges, with a finite product: a pole reaches the origin with a non-zero residue. This is critical slowing down. It differs from the large-$x$ crossover of Section~\ref{sec:weight}, in which the rate stays finite while the weight vanishes. For $\delta\lambda<0$ the same pole moves into the upper half-plane and becomes the unique growing mode found above.

In the stable regime, the dissipative part of the response is positive. For real $\omega$ the equation obeyed by $W$ has real coefficients, so that the flux $f\,\im(\bar W\partial_sW)$ is independent of $s$. Normalising the ingoing solution so that $|W|\to1$ at the horizon, where $W\simeq(r-\rh)^{-\iu\omega/2\rh}$, the flux there equals $-\omega/\rh$. Evaluated at the wall, this gives $\im Y_c=-(\omega/\rh)/|W_c|^2$, and hence:
\begin{equation}\label{eq:absorption}
\frac{\im\cK_{c,\lambda}(\omega)}{\omega}=\frac{\nu^2}{\rh\,|W_c|^2\,|Y_c+\lambda\nu^2|^2}\geq0\,.
\end{equation}
The factor $|W_c|^{-2}$, which reduces to $U_c^{-2}$ at zero frequency, measures how much of the wall mode reaches the horizon. It will reappear after boundary gauging, where it fixes the leading half-width of the electric pole in Section~\ref{sec:electricpole}.

Finally, let us show that a purely damped pole exists for $0<\nu<1$, $0\leq\nu\lambda<1$ and any finite wall. Consider the wall determinant $\mathcal{D}_c=Y_c+\lambda\nu^2$ for real $\gamma$ between $0$ and $\nu$. At $\gamma=\nu$ we have $a_\omega=0$ in Eq.~\eqref{eq:ingoing}, so that the hypergeometric function equals one and $Y_c=-\nu$ exactly; hence $\mathcal{D}_c=-\nu(1-\nu\lambda)<0$. On the other hand, by Eq.~\eqref{eq:riccati}, wherever $Y=-\gamma$ one has $\partial_sY=\nu^2-\gamma^2>0$. Since $Y$ starts at $-\gamma$ at the horizon and increases from there, it stays above $-\gamma$, so that $\mathcal{D}_c>\lambda\nu^2-\gamma\geq0$ for $0<\gamma\leq\lambda\nu^2$; at $\gamma=0$ we have $\mathcal{D}_c=Y_0(\lc)+\lambda\nu^2>0$ directly. It follows that $\mathcal{D}_c$ vanishes at a real value of $\gamma$ between $\lambda\nu^2$ and $\nu$: a purely damped pole exists. It is unique in the weak-mass regimes controlled above, and at the finite-mass points which we have checked numerically.

\section{Moving a wall versus integrating out a shell}\label{sec:shell}

The crossover of Section~\ref{sec:doublescaling} compares a family of wall problems, each with the same boundary condition imposed at a different radius. This is not the same as describing a single ultraviolet theory at different radial scales. In holographic Wilsonian renormalisation \cite{Faulkner:2010jy,Heemskerk:2010hk,Sin:2011yh} and in the membrane paradigm \cite{Iqbal:2008by}, one integrates out the region between an interior surface and the true boundary. This induces an action on the interior surface which changes with its position in such a way that physical observables do not. In this section we carry this out exactly for the homogeneous density problem, including the coupling to the source and its contact term. We proceed in four steps. In Section~\ref{sec:transfer} we write the radial evolution between two radii as a matrix. In Section~\ref{sec:shellint} we integrate out the shell between the wall and an outer boundary at which the ultraviolet data are fixed. In Section~\ref{sec:cutoffindep} we show that the resulting response does not depend on the position of the wall, and in Section~\ref{sec:addition} we use this to reinterpret the crossover. This also explains why, at small $\nu$, the position of the wall and the coupling $\lambda$ enter only through the scale $r_\star$ of Eq.~\eqref{eq:rstar}.

\subsection{A canonical pair and the transfer matrix}\label{sec:transfer}

Let us take $\rh<\rc<R$, where $R$ is the radius at which the ultraviolet data are imposed, and let a subscript $R$ denote the value of a quantity at $r=R$, as the subscript $c$ does at the wall. The density problem involves two radial functions: the potential $B_t$, which is the source at the wall, and the radial electric flux $W$, which is the density. By the definition of $W$ and by Eq.~\eqref{eq:reconstruct}, they are related by:
\begin{equation}\label{eq:pair}
B_t=\frac{rfW'}{\nu^2}\,,\qquad W=r\big(B_t'+\iu\omega B_r\big)\,,\qquad B_r=-\frac{\iu\omega}{\nu^2r^3f}\,W\,,
\end{equation}
where a prime denotes $d/dr$. Eliminating $B_r$ from the second relation by means of the third, these become a pair of first-order equations, which we write in matrix form:
\begin{equation}\label{eq:firstorder}
\frac{d}{dr}\begin{pmatrix}B_t\\W\end{pmatrix}=\begin{pmatrix}0&\mathsf{a}\\ \mathsf{b}&0\end{pmatrix}\begin{pmatrix}B_t\\W\end{pmatrix}\,,\qquad\mathsf{a}(r)\equiv\frac{1}{r}-\frac{\omega^2}{\nu^2r^3f}\,,\qquad\mathsf{b}(r)\equiv\frac{\nu^2}{rf}\,.
\end{equation}
We write the coefficient functions $\mathsf{a}$ and $\mathsf{b}$, and the matrices introduced below, in sans-serif type, to distinguish them from the boundary gauge field $a$ and from the temperature $T$. Note that this first-order form never divides by $\mathsf{a}$, which can vanish at a regular radius; a second-order equation for $B_t$ alone would require such a division.

Eq.~\eqref{eq:firstorder} has the form of Hamilton's equations, with $r$ in the role of time, $B_t$ in that of a coordinate and $W$ in that of its conjugate momentum. Indeed, it follows from varying the radial action:
\begin{equation}\label{eq:radialaction}
S[\rc,R]=\int_{\rc}^{R}dr\,\big(W\,B_t'-\mathcal{H}\big)\,,\qquad\mathcal{H}\equiv\frac12\,\mathsf{a}\,W^2-\frac12\,\mathsf{b}\,B_t^2\,.
\end{equation}
On a solution, the variation of this action and its value, the on-shell action $S_{\text{on}}$, are given by~\footnote{Products of fields stand for the corresponding bilinears in the Fourier modes of frequencies $\omega$ and $-\omega$; the Gaussian calculation can be performed at Euclidean frequency and continued, the shell itself having no horizon.}:
\begin{equation}\label{eq:radialvar}
\delta S=W_R\,\delta B_{t,R}-W_c\,\delta B_{t,c}\,,\qquad S_{\text{on}}=\frac12\big(B_{t,R}W_R-B_{t,c}W_c\big)\,.
\end{equation}
At the wall, which is now the lower end of the region, the first relation is Eq.~\eqref{eq:wallvar} with the opposite sign.

Since Eq.~\eqref{eq:firstorder} is linear, the values of the pair at two radii $r_1$ and $r_2$ are related by a matrix, the transfer matrix $\mathsf{T}$:
\begin{equation}\label{eq:transferdef}
\begin{pmatrix}B_t(r_2)\\W(r_2)\end{pmatrix}=\mathsf{T}(r_2,r_1)\begin{pmatrix}B_t(r_1)\\W(r_1)\end{pmatrix}\,,\qquad\mathsf{T}(R,\rc)\equiv\begin{pmatrix}\mathsf{T}_{11}&\mathsf{T}_{12}\\ \mathsf{T}_{21}&\mathsf{T}_{22}\end{pmatrix}\,,
\end{equation}
where the entries $\mathsf{T}_{ij}$ always refer to the transfer from the wall to the outer boundary. The matrix in Eq.~\eqref{eq:firstorder} has zero trace, so that the determinant of $\mathsf{T}$ does not change with $r_2$; since $\mathsf{T}(r_1,r_1)=\mathds{1}$, it is equal to one:
\begin{equation}\label{eq:detT}
\mathsf{T}_{11}\mathsf{T}_{22}-\mathsf{T}_{12}\mathsf{T}_{21}=1\,.
\end{equation}
The transfer matrix can be written explicitly in terms of the two solutions $W_\pm$ of the equation obeyed by $W$ which have a pure power-law behaviour at the boundary, $W_\pm\simeq(\rh/r)^{\pm\nu}$ as $r\to\infty$. Each of them determines a solution $(B_t,W)$ of Eq.~\eqref{eq:firstorder} through Eq.~\eqref{eq:pair}, and we place these two solutions side by side as the columns of a matrix $\mathsf{W}$. With $y=\rh^2/r^2$ and $\gamma=\iu\omega/\rh$ as before, we have:
\begin{equation}\label{eq:frobpair}
\begin{split}
W_\pm&\equiv y^{\pm\nu/2}(1-y)^{-\gamma/2}\,\Fhyp\Big(\pm\frac{\nu}{2}-\frac{\gamma}{2},1\pm\frac{\nu}{2}-\frac{\gamma}{2};1\pm\nu;y\Big)\,,\\
\mathsf{W}(r)&\equiv\begin{pmatrix}rfW'_+/\nu^2&rfW'_-/\nu^2\\ W_+&W_-\end{pmatrix}\,,
\end{split}
\end{equation}
and the transfer matrix is $\mathsf{T}(r_2,r_1)=\mathsf{W}(r_2)\mathsf{W}(r_1)^{-1}$. The inverse exists because the Wronskian $rf\,(W_+W'_--W_-W'_+)$ is independent of $r$, and it equals $2\nu$, as follows from the behaviour at large $r$. At integer $\nu$ the two power-law solutions need a logarithmic replacement, but the transfer matrix between two finite radii is regular there: it is uniquely defined by Eq.~\eqref{eq:firstorder} together with $\mathsf{T}(r_1,r_1)=\mathds{1}$.

\subsection{Integrating the shell with a fixed ultraviolet source}\label{sec:shellint}

Let us now fix the data at the outer boundary and integrate out the shell. We take these data to be the mixed combination of Eq.~\eqref{eq:robin}, imposed at $r=R$ with a coupling $\lambda_R$: we hold fixed the source $\mu_R\equiv B_{t,R}+\lambda_RW_R$, which corresponds to adding $\frac{\lambda_R}{2}W_R^2$ to the action; Dirichlet data are $\lambda_R=0$. For fixed $\mu_R$ the action of the shell becomes a function of the remaining free value, $B_{t,c}$ at the wall. To find it, we express $W_c$ and $W_R$ in terms of $B_{t,c}$ and $\mu_R$ using Eq.~\eqref{eq:transferdef}. It is convenient to combine the entries of the transfer matrix which appear with $\lambda_R$, $\tilde{\mathsf{T}}_{11}\equiv\mathsf{T}_{11}+\lambda_R\mathsf{T}_{21}$ and $\tilde{\mathsf{T}}_{12}\equiv\mathsf{T}_{12}+\lambda_R\mathsf{T}_{22}$, so that $\mu_R=\tilde{\mathsf{T}}_{11}B_{t,c}+\tilde{\mathsf{T}}_{12}W_c$ and, by Eq.~\eqref{eq:detT}, $\tilde{\mathsf{T}}_{11}\mathsf{T}_{22}-\tilde{\mathsf{T}}_{12}\mathsf{T}_{21}=1$. Solving for $W_c$ and $W_R$ and inserting into the on-shell action, we obtain the exact action of the shell:
\begin{equation}\label{eq:shellfunctional}
\begin{split}
S_{\text{UV}}[B_{t,c};\mu_R]&=\frac12\,\mathcal{F}_c\,B_{t,c}^2-\mathcal{Z}_c\,B_{t,c}\,\mu_R+\frac12\,\mathcal{C}_c\,\mu_R^2\,,\\
\mathcal{F}_c&\equiv\frac{\tilde{\mathsf{T}}_{11}}{\tilde{\mathsf{T}}_{12}}\,,\qquad\mathcal{Z}_c\equiv\frac{1}{\tilde{\mathsf{T}}_{12}}\,,\qquad\mathcal{C}_c\equiv\frac{\mathsf{T}_{22}}{\tilde{\mathsf{T}}_{12}}\,.
\end{split}
\end{equation}
In accordance with Eq.~\eqref{eq:radialvar}, it obeys $\partial S_{\text{UV}}/\partial B_{t,c}=-W_c$ and $\partial S_{\text{UV}}/\partial\mu_R=W_R$. The three coefficients have a simple meaning: $\mathcal{F}_c$ is the quadratic kernel which the shell induces on the wall, $\mathcal{Z}_c$ transmits the fixed ultraviolet source to the wall, and $\mathcal{C}_c$ is the contact term of that source. Keeping only $\mathcal{F}_c$ reproduces the homogeneous boundary condition, which fixes the poles, but not the ultraviolet two-point function or its residues; for these $\mathcal{Z}_c$ and $\mathcal{C}_c$ are needed as well.

The same data can be written as a mixed condition at the wall. Dividing the expression for $\mu_R$ above by $\tilde{\mathsf{T}}_{11}$, we see that the shell induces at the wall, in the form of Eq.~\eqref{eq:robin}, a coupling $\lambda_c$ and a source $\mu_{\lambda_c}$:
\begin{equation}\label{eq:induced}
\mu_{\lambda_c}\equiv B_{t,c}+\lambda_c\,W_c=\frac{\mu_R}{\tilde{\mathsf{T}}_{11}}\,,\qquad\lambda_c\equiv\frac{\tilde{\mathsf{T}}_{12}}{\tilde{\mathsf{T}}_{11}}\,.
\end{equation}
Note that $\mathcal{F}_c=1/\lambda_c$. Thus, both the coupling and the source change with the position of the wall; in particular, holding the source at the wall equal to $\mu_R$ while changing $\lambda_c$ would change the normalisation of the operator.

Let us now ask how these data change when the wall is moved. Since $\mathsf{T}(R,\rc)$ is $\mathsf{W}(R)$ times the inverse of $\mathsf{W}(\rc)$, its derivative with respect to the position of the wall is minus $\mathsf{T}(R,\rc)$ times the matrix of Eq.~\eqref{eq:firstorder} evaluated at the wall. Inserting this into Eqs.~\eqref{eq:shellfunctional} and~\eqref{eq:induced}, we obtain the flow equations, in which a prime now denotes $d/d\rc$:
\begin{equation}\label{eq:flow}
\begin{split}
\mathcal{F}_c'&=\mathsf{a}_c\mathcal{F}_c^2-\mathsf{b}_c\,,\qquad\mathcal{Z}_c'=\mathsf{a}_c\mathcal{F}_c\mathcal{Z}_c\,,\qquad\mathcal{C}_c'=\mathsf{a}_c\mathcal{Z}_c^2\,,\\
\lambda_c'&=\mathsf{b}_c\lambda_c^2-\mathsf{a}_c\,,\qquad\mu_{\lambda_c}'=\mathsf{b}_c\lambda_c\,\mu_{\lambda_c}\,.
\end{split}
\end{equation}
They also follow from the Hamilton--Jacobi equation of the radial action, $\partial_{\rc}S_{\text{UV}}=\mathcal{H}$, evaluated at the wall with $W_c=-\partial S_{\text{UV}}/\partial B_{t,c}$. Since $\mathsf{a}_c$ depends on $\omega$, even a constant $\lambda_R$ generates a frequency-dependent coupling at the wall.

Let us note the simplest consequence of Eq.~\eqref{eq:flow}. At $\omega=0$, and to leading order as $\nu\to0$, we have $\mathsf{a}_c=1/\rc$ and $\mathsf{b}_c=0$, so that $\lambda_c'=-1/\rc$: the coupling of the mixed condition runs logarithmically, $\lambda_c=\lambda_R+\log(R/\rc)$. Hence the combination $\lc+\lambda_c=\log(R/\rh)+\lambda_R$ does not depend on the position of the wall. Since $\lc+\lambda_c=\log(r_\star/\rh)$, this is the statement that the scale $r_\star=\rc\,\eu^{\lambda_c}$ of Eq.~\eqref{eq:rstar} is invariant under the flow, exactly as the corresponding scale of \cite{Das:2022auy,Hofman:2017vwr,Faulkner:2012gt} is invariant under the logarithmic running of the photon coupling.

\subsection{The physical response is independent of the matching radius}\label{sec:cutoffindep}

We now show that the response of the ultraviolet theory does not depend on where the wall is placed. The region inside the wall, $\rh<r<\rc$, with the ingoing condition at the horizon, contributes $\frac12\cK_cB_{t,c}^2$ to the on-shell action, where $\cK_c=W_c/B_{t,c}$ is the interior response of Eq.~\eqref{eq:Kc}. Adding this to the action of the shell, Eq.~\eqref{eq:shellfunctional}, and extremising with respect to $B_{t,c}$, which is no longer held fixed, gives $(\cK_c+\mathcal{F}_c)B_{t,c}=\mathcal{Z}_c\,\mu_R$. Inserting this back, we obtain the response $\cK_{R,\lambda_R}$ of the ultraviolet theory to its source $\mu_R$:
\begin{equation}\label{eq:KR}
\cK_{R,\lambda_R}=\mathcal{C}_c-\frac{\mathcal{Z}_c^2}{\cK_c+\mathcal{F}_c}=\frac{\mathsf{T}_{21}+\mathsf{T}_{22}\,\cK_c}{\tilde{\mathsf{T}}_{11}+\tilde{\mathsf{T}}_{12}\,\cK_c}\,,
\end{equation}
where the second form follows from Eqs.~\eqref{eq:shellfunctional} and~\eqref{eq:detT}. It is $W_R/\mu_R$, as it should be.

The independence of $\cK_{R,\lambda_R}$ from $\rc$ can be proved directly from the flow equations. By Eq.~\eqref{eq:firstorder}, the interior response obeys $\cK_c'=\mathsf{b}_c-\mathsf{a}_c\cK_c^2$, and together with Eq.~\eqref{eq:flow} this gives $(\cK_c+\mathcal{F}_c)'=\mathsf{a}_c(\mathcal{F}_c-\cK_c)(\cK_c+\mathcal{F}_c)$. Differentiating Eq.~\eqref{eq:KR} with respect to $\rc$, we then find:
\begin{equation}\label{eq:cutoffindep}
\frac{d\cK_{R,\lambda_R}}{d\rc}=\mathsf{a}_c\mathcal{Z}_c^2-\frac{2\mathsf{a}_c\mathcal{F}_c\mathcal{Z}_c^2}{\cK_c+\mathcal{F}_c}+\frac{\mathsf{a}_c(\mathcal{F}_c-\cK_c)\mathcal{Z}_c^2}{\cK_c+\mathcal{F}_c}=0\,.
\end{equation}
Note that the cancellation requires all three terms: it would fail if either the source transmission $\mathcal{Z}_c$ or the contact term $\mathcal{C}_c$ were discarded.

The same holds for each pole separately. Let us normalise the ingoing solution by a non-zero factor which is analytic in $\omega$, and define $\mathcal{D}_R(\omega)\equiv\tilde{\mathsf{T}}_{11}B_{t,c}+\tilde{\mathsf{T}}_{12}W_c$ and $\mathcal{N}_R(\omega)\equiv\mathsf{T}_{21}B_{t,c}+\mathsf{T}_{22}W_c$. By Eq.~\eqref{eq:transferdef}, these are the values of $\mu_R$ and $W_R$ for the same solution at the outer boundary, and hence they do not depend on $\rc$. Thus, the poles of $\cK_{R,\lambda_R}=\mathcal{N}_R/\mathcal{D}_R$, which are the zeros of $\mathcal{D}_R$, and the residues there, $\mathcal{N}_R/\partial_\omega\mathcal{D}_R$, do not depend on the matching radius either. By contrast, a pole of the interior response $\cK_c$ is generically not a pole of the ultraviolet theory: as $\cK_c\to\infty$, Eq.~\eqref{eq:KR} tends to the finite value $\mathsf{T}_{22}/\tilde{\mathsf{T}}_{12}$.

To summarise: changing the fixed ultraviolet data can change the spectrum, whereas changing only the matching radius cannot.

\subsection{The hyperbolic addition formula}\label{sec:addition}

The exact construction gives a transparent check of the crossover of Section~\ref{sec:doublescaling}. Let us place both the wall and the outer boundary deep in the asymptotic region, $\rh\ll\rc<R$, and consider low frequencies, $|\omega|\ll\nu\rc$. There Eq.~\eqref{eq:firstorder} has $\mathsf{a}\simeq1/r$ and $\mathsf{b}\simeq\nu^2/r$, so that in the variable $\log r$ its coefficients are constant, and the transfer matrix is a matrix exponential. With $x=\nu\lc$ as in Section~\ref{sec:doublescaling} and $x_R\equiv\nu\log(R/\rh)$, so that $x_R-x=\nu\log(R/\rc)$, it is given by:
\begin{equation}\label{eq:Tasym}
\mathsf{T}(R,\rc)\simeq\begin{pmatrix}\cosh(x_R-x)&\nu^{-1}\sinh(x_R-x)\\ \nu\sinh(x_R-x)&\cosh(x_R-x)\end{pmatrix}\,.
\end{equation}
Let us first take Dirichlet data at the outer boundary, $\lambda_R=0$. By Eq.~\eqref{eq:induced}, the shell then induces at the wall the coupling and the source:
\begin{equation}\label{eq:inducedasym}
\lambda_c\simeq\frac{\tanh(x_R-x)}{\nu}\,,\qquad\mu_{\lambda_c}\simeq\frac{\mu_R}{\cosh(x_R-x)}\,.
\end{equation}
On the other hand, for a purely damped mode, $\omega=-\iu\Gamma$ with $\hg=\Gamma/(\rh\nu)$, the logarithmic derivative of the ingoing solution at the wall is given by Eq.~\eqref{eq:WcDS}. The pole condition of the ultraviolet theory, written at the wall, is $Y_c+\nu^2\lambda_c=0$, and it becomes:
\begin{equation}\label{eq:addition}
\frac{\tanh x-\hg}{1-\hg\tanh x}=-\tanh(x_R-x)\quad\Longrightarrow\quad\hg=\frac{\tanh x+\tanh(x_R-x)}{1+\tanh x\,\tanh(x_R-x)}=\tanh x_R\,.
\end{equation}
Thus, the position of the wall has cancelled by the addition formula for the hyperbolic tangent, and the rate, $\rh\nu\tanh x_R$, is set by the outer boundary alone. The crossover is therefore a property of the physical outer boundary $R$; it does not run with the matching radius. By contrast, imposing $\lambda_c=0$ at the wall, instead of the induced value in Eq.~\eqref{eq:inducedasym}, would give $\hg=\tanh x$: this is the different theory, with Dirichlet data at $\rc$, which we studied in Section~\ref{sec:wall}.

For mixed data at the outer boundary the same calculation gives:
\begin{equation}\label{eq:additionmixed}
\frac{\Gamma}{\rh\nu}\simeq\frac{\tanh x_R+\nu\lambda_R}{1+\nu\lambda_R\tanh x_R}=\tanh\big(x_R+\artanh(\nu\lambda_R)\big)\,,
\end{equation}
which is Eq.~\eqref{eq:DSleading} with the wall at $R$. For small $\nu$ the argument $x_R+\artanh(\nu\lambda_R)$ reduces to $\nu\log(r_\star/\rh)$ with $r_\star=R\,\eu^{\lambda_R}$, which is the scale of Eq.~\eqref{eq:rstar} for a wall at $R$.

\section{Integrating the boundary photon}\label{sec:photon}

In Sections~\ref{sec:wall} and~\ref{sec:shell} the dual scalar $\thc$ was held fixed at the wall. Because of the boundary term in Eq.~\eqref{eq:bdyidentity}, fixing $\thc$ is the Legendre transform of fixing the boundary value of $V$. Hence, in this ensemble the boundary value of $V$ is not held fixed: its field strength is the response $\cO$, and the boundary photon is already integrated over, although with no kinetic term of its own. This is the precise sense in which the dualised bulk theory describes a gauged boundary theory, as anticipated in \cite{Das:2022auy}. To realise Eq.~\eqref{eq:anomaly} with a dynamical electric field on its right-hand side, as in the Schwinger model, we now give the boundary photon a Maxwell term with coupling $e^2$. Holographic models of two-dimensional gauge theory in which a boundary photon combines with $\AdS_3$ Chern--Simons terms to produce a Schwinger mass were studied in \cite{Yee:2011yn}. The local dual action does not decide how the integral is to be done; we now make one complete choice and carry it out exactly, in the framework of Abelian duality in the presence of boundaries \cite{Kapustin:2009av,Beasley:2014ila}. The result is a frequency-dependent boundary condition on the density master field, and with it a change of the wall determinant. The fixed-$\thc$ ensemble of Sections~\ref{sec:wall} and~\ref{sec:shell} is recovered, for non-zero modes, as $e^2\to\infty$. Mixed boundary conditions which make a boundary photon dynamical are also the standard device of the holographic literature on plasmons \cite{Gran:2018vdn,Baggioli:2019aqf} and on magnetohydrodynamics \cite{Ahn:2022azl}.

\subsection{The ensemble}\label{sec:ensemble}

We use the Euclidean BTZ geometry $\mathcal{M}=D^2_{r\tau}\times S^1_x$, in which the directions $(r,\tau)$ form a disc and $x$ is a circle of length $L_x$, with metric:
\begin{equation}\label{eq:EBTZ}
ds^2=r^2f\,d\tau^2+\frac{dr^2}{r^2f}+r^2dx^2\,,\qquad\tau\sim\tau+\frac{1}{T}\,,\qquad x\sim x+L_x\,,
\end{equation}
and with the wall $\Sigma\equiv\{r=\rc\}$, which is the surface on which the two-dimensional theory of Section~\ref{sec:benchmark} is defined. The induced metric on $\Sigma$ is $N_c^2\,d\tau^2+\rc^2dx^2$ with the lapse $N_c\equiv\rc\sqrt{f_c}$, so that its area element is $\rc N_c$. We choose independently compact $\Uone_A\times\Uone_V$, $K\in\mathbb{Z}\setminus\{0\}$, positive couplings $g_A^2$, $g_V^2$, $e^2$, smooth bulk bundles and no monopole or charged-line insertions; we do not sum over other bulk geometries with the same boundary. The boundary value $A_\Sigma\equiv A|_\Sigma$ of the axial connection is held fixed, including its holonomies, while the boundary value $a\equiv V|_\Sigma$ of the vector connection is integrated, including its flat holonomies, with the Euclidean action:
\begin{equation}\label{eq:ISigma}
S_E^{\Sigma}[a,\Theta]=\frac{1}{2e^2}\int_\Sigma f\wedge\star_\Sigma f-\frac{\iu}{2\pi}\int_\Sigma\Theta\,f\,,\qquad f\equiv da\,,
\end{equation}
where $\Theta$ is a compact source. We take $\Theta$ to have no winding on $\Sigma$; this is used in the mean subtraction in Eq.~\eqref{eq:ISigmaeff}. For a winding $\Theta$ the integral over the holonomies of $a$ would instead force the winding of $\thc$ to equal that of $\Theta$~\footnote{The sign of the $\Theta$ term corresponds to the Lorentzian coupling $+\int\Theta f/2\pi$, so that $\Theta=-\theta$ relative to the Euclidean convention in Eq.~\eqref{eq:thetaterm}. This prevents a Euclidean source convention from flipping the Lorentzian anomaly.}. The partition function is:
\begin{equation}\label{eq:Zc}
Z_c[A_\Sigma,\Theta]=\int\frac{\mathcal{D}a}{\mathcal{G}_\Sigma}\;\eu^{-S_E^{\Sigma}[a,\Theta]}\int_{A|_\Sigma=A_\Sigma,\,V|_\Sigma=a}\frac{\mathcal{D}A\,\mathcal{D}V}{\mathcal{G}_{\text{bulk}}}\;\eu^{-S_E^{\text{pre}}[A,V]}\,,
\end{equation}
where $S_E^{\text{pre}}$ is the Euclidean continuation of the action $S_{\text{pre}}$ of Eq.~\eqref{eq:Spre}, the inner integral is taken over fields which are regular at the Euclidean horizon, which is the ingoing condition in real time, and $\mathcal{G}_\Sigma$ and $\mathcal{G}_{\text{bulk}}$ are the groups of gauge transformations on the wall and in the bulk.

Note that every boundary gauge field in Eq.~\eqref{eq:Zc} has zero total flux. Indeed, $f$ is the restriction to the wall of the bulk field strength $F=dV$, and since the wall is the whole boundary of $\mathcal{M}$, Stokes' theorem gives $\int_\Sigma f=\int_{\mathcal{M}}dF=0$. We shall use this in Section~\ref{sec:parentbdy}. It also means that a constant $\Theta$ decouples here for a geometric reason, which is different from the fermionic argument for the $\theta$-independence of the Schwinger model; boundary gauge fields with non-zero flux would require monopole insertions or a second boundary.

\subsection{The boundary integral and the operator identity}\label{sec:parentbdy}

The Euclidean parent action is:
\begin{equation}\label{eq:Ipar}
\begin{split}
S_E^{\text{par}}=\ &\frac{1}{2g_A^2}\int_{\mathcal{M}}G\wedge\star G+\frac{1}{2g_V^2}\int_{\mathcal{M}}F\wedge\star F-\frac{\iu}{2\pi}\int_{\mathcal{M}}(d\thc-KA)\wedge F\\
&+\frac{\iu}{2\pi}\int_\Sigma(\thc-\Theta)f+\frac{1}{2e^2}\int_\Sigma f\wedge\star_\Sigma f\,,
\end{split}
\end{equation}
where, for a $\thc$ with non-trivial winding, the topological terms are understood to include the contributions of the transition functions. Varying a single-valued fluctuation of $\thc$ gives $\frac{\iu}{2\pi}\int_{\mathcal{M}}\delta\thc\,dF+\frac{\iu}{2\pi}\int_\Sigma\delta\thc\,(f-F|_\Sigma)$. Thus, the multiplier imposes both $dF=0$ and $F|_\Sigma=f$, and with $F=dV$, $V|_\Sigma=a$ the two $\thc$ terms cancel and Eq.~\eqref{eq:Zc} is recovered. The boundary multiplier supplies the condition which the bulk constraint alone does not. Conversely, the $F$ equation is algebraic with imaginary saddle $\star F=\frac{\iu g_V^2}{2\pi}H_c$, and completing the square gives:
\begin{equation}\label{eq:Idual}
S_E^{\text{dual}}=\frac{1}{2g_A^2}\int G\wedge\star G+\frac{g_V^2}{8\pi^2}\int H_c\wedge\star H_c+\frac{\iu}{2\pi}\int_\Sigma(\thc-\Theta)f+\frac{1}{2e^2}\int_\Sigma f\wedge\star_\Sigma f\,,
\end{equation}
with a positive scalar kinetic term.

We now perform the boundary integral. Let $\langle\thc-\Theta\rangle_\Sigma$ denote the average of $\thc|_\Sigma-\Theta$ over $\Sigma$, and let $\mathbb{P}_\perp$ be the projector which removes this average, $\mathbb{P}_\perp(\thc-\Theta)\equiv(\thc-\Theta)-\langle\thc-\Theta\rangle_\Sigma$. Since $\int_\Sigma f=0$, only $\mathbb{P}_\perp(\thc-\Theta)$ couples to $f$. Writing the two-form $f$ in terms of its dual scalar, $f=(\star_\Sigma f)\,\vol_\Sigma$, and noting that on a torus every smooth two-form of zero integral is exact, we complete the square:
\begin{equation}\label{eq:bdysquare}
\begin{split}
&\frac{1}{2e^2}\int_\Sigma(\star_\Sigma f)^2\,\vol_\Sigma+\frac{\iu}{2\pi}\int_\Sigma(\star_\Sigma f)\,\mathbb{P}_\perp(\thc-\Theta)\,\vol_\Sigma\\
&\qquad=\frac{1}{2e^2}\int_\Sigma\Big[\star_\Sigma f+\frac{\iu e^2}{2\pi}\,\mathbb{P}_\perp(\thc-\Theta)\Big]^2\vol_\Sigma+\frac{e^2}{8\pi^2}\int_\Sigma\big[\mathbb{P}_\perp(\thc-\Theta)\big]^2\,\vol_\Sigma\,.
\end{split}
\end{equation}
The exact effective boundary action is therefore:
\begin{equation}\label{eq:ISigmaeff}
S_E^{\Sigma,\text{eff}}=\frac{e^2}{8\pi^2}\int_\Sigma(\thc-\Theta)\,\mathbb{P}_\perp(\thc-\Theta)\,\vol_\Sigma\,,
\end{equation}
which is invariant under shifts of $\thc$ by $2\pi$; the constant mode of $\thc$ does not acquire a quadratic potential. Together with the bulk scalar momentum it produces the wall condition:
\begin{equation}\label{eq:wallcondition}
g_V^2\,\hat n^\mu H_{c\mu}+e^2\,\mathbb{P}_\perp(\thc-\Theta)=0\,,
\end{equation}
with $\hat n^\mu$ the outward unit normal to the wall. For every non-zero Fourier mode this says $\Theta=\thc+(g_V^2/e^2)\,\hat n^\mu H_{c\mu}$, while for the constant mode it says only $\hat n^\mu H_{c\mu}=0$. This is a mixed boundary condition on the bulk scalar: the Maxwell coupling of the boundary photon is a double-trace coupling for the scalar operator, exactly as the double-trace coupling of the two-form current is the photon coupling in \cite{Das:2022auy,Hofman:2017vwr}. The difference is that this deformation is marginal in four dimensions and irrelevant here.

The holonomies of $a$ around the two cycles of the wall are angles, and we integrate over them with the uniform measure. Smooth extension through the thermal disc forbids a winding of $\thc$ around the thermal circle, and the integral over the holonomy of $a$ around that circle projects out the winding of $\thc$ around the spatial circle when $\Theta$ has no winding. The constant mode of $\thc$ is thus integrated over a compact range, and there is no divergent Gaussian zero mode.

Let us return to Lorentzian signature. The bulk on-shell variation at the wall is:
\begin{equation}\label{eq:wallvarcompact}
\delta S_{\text{bulk}}=\int dt\,dx\,\big[j^i_A\,\delta A_i+P_c\,\delta\thc\big]\,,\qquad j^i_A\equiv-\frac{\sqrt{-g}}{g_A^2}\,G^{ri}\,,\qquad P_c\equiv-\frac{g_V^2}{4\pi^2}\sqrt{-g}\,H_c^r\,,
\end{equation}
where $P_c$ is the momentum conjugate to $\thc$ at the wall, and the parent boundary term is now $-\int(\thc-\Theta)f/2\pi$. Let $S_{\text{eff}}$ denote the Lorentzian action which results from the integral over $a$. The variation with respect to $\thc$, and the derivative of $S_{\text{eff}}$ with respect to the source $\Theta$, give:
\begin{equation}\label{eq:Pc}
P_c=\frac{f_{tx}}{2\pi}\,,\qquad\cO_\Theta\equiv\frac{\delta S_{\text{eff}}}{\delta\Theta}=\frac{f_{tx}}{2\pi}\,.
\end{equation}
Thus, the scalar response becomes the dynamical topological density of the integrated boundary photon, with normalisation fixed by the parent action. The combined transformation $A\to A+d\Lambda$, $\thc\to\thc+K\Lambda$, $\Theta\to\Theta+K\Lambda$ leaves the completed functional invariant, and integrating the source variation by parts gives:
\begin{equation}\label{eq:operatorid}
\partial_ij^i_A=K\,\cO_\Theta=\frac{K}{2\pi}\,f_{tx}\,.
\end{equation}
For $|K|=2q$, and with the sign of $K$ fixed by the orientation conventions of Section~\ref{sec:minusone}, this is Eq.~\eqref{eq:anomaly}, now as an operator identity in a specified gauged ensemble, with $\cO_\Theta$ the current $\jm$ of the $(-1)$-form symmetry.

\subsection{The density response after gauging}\label{sec:gaugeddensity}

At zero spatial momentum the result is particularly simple. We use the canonical normalisation of Section~\ref{sec:canonical}, with the signed mass $q_A=Kg_Ag_V/2\pi$, so that the density is $n=W_c$ and $j^t_A=n/g_A$. The Ward identity gives $P_c=-\iu\omega n/(Kg_A)$, and Eq.~\eqref{eq:wallcondition} gives $\thc-\Theta=4\pi^2P_c/(e^2\rc N_c)$; the area element $\rc N_c$ appears because $n$ is a coordinate density whereas $e^2$ is defined with the proper wall metric. Hence the wall value of the field $B_t$ of Eq.~\eqref{eq:Bdef}, written in terms of the compactly normalised $A_t$ and $\thc$ at the wall, is:
\begin{equation}\label{eq:Btgauged}
\begin{split}
B_{t,c}&=\frac{A_t+\iu\omega\thc/K}{g_A}=\mu_g+\frac{\eta_c\,\omega^2}{\nu^2}\,n\,,\\
\mu_g&\equiv\frac{A_t+\iu\omega\Theta/K}{g_A}\,,\qquad\eta_c\equiv\frac{g_V^2}{e^2\,\rc N_c}>0\,.
\end{split}
\end{equation}
Here $\mu_g$ is the source of the gauged problem: it is $B_{t,c}$ with the dynamical field $\thc$ replaced by its source $\Theta$. The response at fixed $\thc$ is the $\cK_c$ of Eq.~\eqref{eq:Kc}, so that $n=\cK_cB_{t,c}$ with $\cK_c=\nu^2/Y_c$. Eliminating $B_{t,c}$ gives the exact response $\cK_g$ of the density to $\mu_g$:
\begin{equation}\label{eq:Kg}
\begin{split}
&\cK_g(\omega)\equiv\frac{\delta n}{\delta\mu_g}=\frac{\nu^2}{Y_c(\omega)-\eta_c\,\omega^2}\,,\\
&\text{source-free condition:}\quad\rc f_c\,W'_c-\eta_c\,\omega^2W_c=0\,,
\end{split}
\end{equation}
with $W$ the same exact ingoing function as before. Note that the gauged condition is not $W'_c=0$ at finite $e^2$; the Dirichlet density ensemble of Section~\ref{sec:wall} is recovered for non-zero modes as $e^2\to\infty$, where the boundary potential fixes $\thc=\Theta$. In other words, the boundary Maxwell term acts as a frequency-dependent coupling $\lambda(\omega)=-\eta_c\omega^2/\nu^2$ in the mixed boundary condition of Eq.~\eqref{eq:robin}.

Let us now find the slow pole. At a fixed wall and small $\nu$, inserting this $\lambda(\omega)$ with $\omega=-\iu\Gamma_g$ into Eq.~\eqref{eq:rateweak} gives:
\begin{equation}\label{eq:rategauged}
\frac{\Gamma_g}{\rh}=\nu^2\lc+\nu^4\Big[-\lc^3+2\lc\,I_1(\lc)-I_2(\lc)+\eta_c\,\rh^2\lc^2\Big]+\bigo(\nu^6)\,,
\end{equation}
where $\Gamma_g$ denotes the rate of the slow pole of the gauged problem, the first three terms in the bracket are the Dirichlet coefficient of Eq.~\eqref{eq:rateweak}, with $I_1$ and $I_2$ the integrals in Eq.~\eqref{eq:I12}, and the last term is the contribution of boundary gauging. 

In the low-frequency approximation the response is $\cK_g\simeq\nu^2/(\nu^2\lc-\iu\omega/\rh-\eta_c\omega^2)$, whose poles are:
\begin{equation}\label{eq:gaugedroots}
\omega_\pm=-\frac{\iu}{2\eta_c\rh}\pm\sqrt{\frac{\nu^2\lc}{\eta_c}-\frac{1}{4\eta_c^2\rh^2}}\,.
\end{equation}
This is precisely the damped oscillator of the hydrodynamic estimate, Eq.~\eqref{eq:oscroots}. To see this, let us return to compact normalisation, in which the anomaly coefficient is $\can=K/2\pi$. To the order retained in the small-$\nu$, low-frequency expansion, the static response of the physical axial density to $A_t$ is $\chi_A\simeq\chi_c/g_A^2=1/(g_A^2\lc)$; the DC conductivity of the bulk Maxwell field $V$ on the BTZ horizon is $\sigma_V\simeq1/(g_V^2\rh)$, by the membrane paradigm \cite{Iqbal:2008by}; and the Maxwell coupling of the boundary photon in coordinate units is $\hat e^2\equiv e^2\,\rc N_c$. Multiplying the denominator of $\cK_g$ by $\hat e^2/g_V^2$, the approximate pole condition takes the oscillator form:
\begin{equation}\label{eq:gaugedhydro}
-\omega^2-\iu\,\hat e^2\sigma_V\,\omega+\frac{\hat e^2\can^2}{\chi_A}=0\,,
\end{equation}
which is Eq.~\eqref{eq:oscillator} with $M^2=\hat e^2\can^2/\chi_A$ and damping $\hat e^2\sigma_V$. Thus, the black hole supplies the Ohmic sector which had to be added by hand in Section~\ref{sec:hydro}, and the boundary Maxwell coupling supplies an additional scale: for $\eta_c\rh^2\gg1$, with both roots in the small-frequency regime, the response passes from two imaginary relaxation poles to a damped pair, which is the holographic counterpart of the Schwinger oscillation. The terms of Eq.~\eqref{eq:Ycweak} dropped in Eq.~\eqref{eq:gaugedroots} correct its roots at relative order $\lc/(\eta_c\rh^2)$ and $\nu^2$. The second root of Eq.~\eqref{eq:gaugedroots} is not reliable when $1/(\eta_c\rh)$ lies outside the small-frequency regime. The polarisation and the absorption at fixed non-zero $\nu$ follow from the full radial solution and are obtained in Section~\ref{sec:electricpole}.

The independent parameters of the compact theory are $K$, $g_A$, $g_V$ and $e^2$, not $\nu$ and $\eta_c$, so that the weak-mass limit depends on a path: $\eta_c$ stays fixed if $g_A\to0$ at fixed $g_V$, whereas it vanishes as $\nu^2$ if $g_V\to0$ at fixed $g_A$, and the gauging correction then first appears at order $\nu^6$. At large cutoff with $e^2$ and $g_V^2$ fixed in proper units, $\eta_c\sim g_V^2/(e^2\rc^2)$ is exponentially small in $\lc$, in accordance with the irrelevance of the deformation, and does not affect the double-scaling crossover at any algebraic order.

Finally, the gauged homogeneous problem has no growing modes. For an assumed mode with $\im\omega>0$, multiplying the equation obeyed by $W$, Eq.~\eqref{eq:radial}, by the complex conjugate $\bar W$, integrating by parts in $r$ and using the source-free condition in Eq.~\eqref{eq:Kg} gives:
\begin{equation}\label{eq:gaugedstab}
\int_{\rh}^{\rc}dr\,\Big[rf\,|W'|^2+\frac{\nu^2}{r}\,|W|^2\Big]=\omega^2\,\Big[\int_{\rh}^{\rc}\frac{dr}{r^3f}\,|W|^2+\eta_c\,|W_c|^2\Big]\,,
\end{equation}
so that $\omega^2$ would be real and positive, which is impossible. This statement does not rely on the approximate roots above.

\subsection{A Schwinger pole in the gauge-invariant electric response}\label{sec:electricpole}

The gauged determinant has a sharper interpretation than a pole of the axial density. In the isolated massless one-flavour Schwinger model, bosonisation gives a free massive scalar: its retarded electric commutator does not depend on the thermal state, and its pole has no linewidth \cite{Sachs:1991en,Das:2012cas}. Here the ingoing BTZ horizon provides an additional absorptive channel, and both the mass and the resulting width can be tested with one and the same electric observable. We now carry out this test.

Let us work in proper wall units. With $N_c$ the lapse of the wall metric, we define the proper frequency $\Omega\equiv\omega/N_c$ and the proper temperature $T_c\equiv\rh/(2\pi N_c)$. The proper electric operator is the wall value of the current of the $(-1)$-form symmetry, $\jm_c\equiv\cO_\Theta/(\rc N_c)=f_{\hat t\hat x}/2\pi$, where hatted indices refer to the orthonormal frame of the wall. With vanishing external axial source we have $P_c=\rc N_c\,\jm_c=-\iu\omega n/(Kg_A)$ and $\mu_g=\iu\omega\Theta/(Kg_A)$, so that Eq.~\eqref{eq:Kg} gives the exact Lorentzian source derivative:
\begin{equation}\label{eq:Kel}
\begin{split}
\cK_{\text{el}}(\Omega)\equiv\frac{\delta\jm_c}{\delta\Theta}&=\frac{e^2}{4\pi^2}\,\frac{\Omega^2}{e^2\Pi_c(\Omega)-\Omega^2}=-\frac{e^2}{4\pi^2}+\frac{e^2}{4\pi^2}\,\frac{e^2\Pi_c(\Omega)}{e^2\Pi_c(\Omega)-\Omega^2}\,,\\
\Pi_c(\Omega)&\equiv\frac{Y_c(N_c\Omega)}{g_V^2\sqrt{f_c}}\,,
\end{split}
\end{equation}
where $Y_c(N_c\Omega)$ denotes the wall function of Eq.~\eqref{eq:Kg} at $\omega=N_c\Omega$, and $\Pi_c$ plays the role of the polarisation of the boundary photon. The contact term $-e^2/4\pi^2$ is that of the boundary Maxwell action and is essential: with it the static response to a constant $\Theta$ vanishes, $\cK_{\text{el}}(0)=0$, exactly as in Eq.~\eqref{eq:chiE}. At a non-zero simple root $\Omega_*$ of the denominator, direct differentiation gives:
\begin{equation}\label{eq:Kelres}
\Res_{\Omega=\Omega_*}\cK_{\text{el}}=\frac{e^2}{4\pi^2}\,\frac{\Omega_*^2}{e^2\,\partial_\Omega\Pi_c(\Omega_*)-2\Omega_*}\neq0\,,
\end{equation}
so that the pole is visible in this electric measurement~\footnote{The sign is that of the Lorentzian source derivative; the retarded commutator at separated points has the opposite sign in the conventions of Section~\ref{sec:benchmark}.}.

We first consider weak gauging at fixed $\nu>0$, a fixed wall and positive $T_c$. Let $U$ be the static solution in Eq.~\eqref{eq:Ustatic}, which obeys $U(0)=1$. Then $Y_c(0)=(f\,\partial_sU/U)_c>0$, and the flux identity above Eq.~\eqref{eq:absorption} gives $Y_c(\omega)=Y_c(0)-\iu\omega/(\rh U_c^2)+\bigo(\omega^2)$. Let us also introduce the static axial susceptibility in compact normalisation and in the same proper units, $\chi_{A,c}\equiv\sqrt{f_c}\,\nu^2/(g_A^2Y_c(0))$, so that $Y_c(0)/(g_V^2\sqrt{f_c})=\can^2/\chi_{A,c}$ with $\can=K/2\pi$. Inserting the expansion of $Y_c$ in the denominator of Eq.~\eqref{eq:Kel}, we find its two roots:
\begin{equation}\label{eq:weakgauging}
\Omega_\pm=\pm\frac{e\,\can}{\sqrt{\chi_{A,c}}}-\frac{\iu}{2}\,e^2\sigma_{\text{el}}+\bigo(e^3)\,,\qquad\sigma_{\text{el}}\equiv\frac{\rc}{\rh\,g_V^2\,U_c^2}\,.
\end{equation}
Thus the squared gap is $e^2\can^2/\chi_{A,c}$, which is the mass term of Eq.~\eqref{eq:oscillator}, now at any $\nu$: it depends only on the anomaly coefficient and on the static susceptibility. The damping is $e^2\sigma_{\text{el}}$, as in Eq.~\eqref{eq:oscillator}, with a conductivity $\sigma_{\text{el}}$ which measures the fraction $U_c^{-2}$ of the static wall mode which reaches the horizon. For $\nu\lc\ll1$ these expressions reduce to those of Section~\ref{sec:gaugeddensity}. Note that a calibration of the gap at a single temperature would not by itself demonstrate a matching to the Schwinger model.

There is a more stringent test, in which the pole reaches the Schwinger mass at fixed boundary coupling. Let us fix $K=2q$ with $q$ a positive integer, the ratio $g_A/g_V=q$, the geometry and $e>0$. On this path $g_A^2=\pi\nu$ and $g_V^2=\pi\nu/q^2$, so that increasing $\nu$ changes only the bulk kinetic couplings. We define:
\begin{equation}\label{eq:MSdef}
M_{\text{S}}\equiv\frac{e\,q}{\sqrt{\pi}}\,,\qquad\varrho_c\equiv\arcosh\frac{\rc}{\rh}\,,
\end{equation}
where $M_{\text{S}}$ is the mass of the charge-$q$ Schwinger model of Section~\ref{sec:benchmark}, which in the realisation of Section~\ref{sec:LLL} is the photon mass in Eq.~\eqref{eq:photonmass}, and $\varrho_c$ is the proper radial distance from the horizon to the wall, and we let $\nu\to\infty$ with $M_{\text{S}}/T_c$ fixed. We shall use the dimensionless frequency $\hat\omega\equiv\omega/\rh$ of Section~\ref{sec:BTZ}, which in proper units is $\hat\omega=\Omega/(2\pi T_c)$. In the coordinate $\varrho\equiv\arcosh(r/\rh)$ the equation obeyed by $W$ takes the form:
\begin{equation}\label{eq:mastervarrho}
\partial_\varrho^2W+\frac{2}{\sinh2\varrho}\,\partial_\varrho W+\Big[\frac{\hat\omega^2}{\sinh^2\varrho}-\nu^2\Big]W=0\,.
\end{equation}
Writing $W=(\varrho/\tanh\varrho)^{1/2}\,\mathscr{W}$ reduces the problem near the horizon to a modified Bessel equation of order $-\iu\hat\omega$ for $\mathscr{W}$ with a bounded potential, which is a small perturbation at large $\nu$. With the ingoing solution normalised as $W\sim\varrho^{-\iu\hat\omega}$ at the horizon, one finds at the wall:
\begin{equation}\label{eq:heavytransfer}
W_c=\frac{\Gamma(1-\iu\hat\omega)\,(\nu/2)^{\iu\hat\omega}\,\eu^{\nu\varrho_c}}{\sqrt{2\pi\nu\tanh\varrho_c}}\,\big[1+\bigo(\nu^{-1})\big]\,,\qquad\frac{Y_c}{\tanh\varrho_c}=\nu-\frac{1}{\sinh2\varrho_c}+\bigo(\nu^{-1})\,.
\end{equation}
The second expression gives the real shift of the mass. The damping is exponentially smaller and cannot be obtained by subtracting truncated series. Instead we use the exact flux at real frequency, $\im Y_c=-\hat\omega/|W_c|^2$, at the zero of the real part of the denominator of Eq.~\eqref{eq:Kel}, where the slope of $\Omega^2-e^2\Pi_c$ is $2M_{\text{S}}+\bigo(\nu^{-1})$. With $|\Gamma(1-\iu\hat\omega)|^2=\pi\hat\omega/\sinh\pi\hat\omega$ this yields:
\begin{equation}\label{eq:heavypole}
\begin{split}
\frac{\re\Omega_+}{M_{\text{S}}}&=1-\frac{1}{2\nu\sinh2\varrho_c}+\bigo(\nu^{-2})\,,\\
\frac{-\im\Omega_+}{M_{\text{S}}}&=\sinh\Big(\frac{M_{\text{S}}}{2T_c}\Big)\,\eu^{-2\nu\varrho_c}\,\big[1+\bigo(\nu^{-1})\big]\,,
\end{split}
\end{equation}
and the residue in Eq.~\eqref{eq:Kelres} tends to $-e^2M_{\text{S}}/8\pi^2$ at the positive pole. Thus, the mode reaches the Schwinger mass and retains its electric weight while the bath remains at non-zero temperature, and its half-width, which is the decay rate of the amplitude, is exponentially small in the product of the bulk mass and the proper distance to the horizon. The estimate holds at fixed $\varrho_c>0$ and fixed $M_{\text{S}}/T_c$; it is not uniform in a simultaneous zero-temperature limit. We have compared Eq.~\eqref{eq:heavypole} with the roots of the exact ingoing determinant at $M_{\text{S}}=0.7$ and $\varrho_c=1$ in AdS units. 
At $\nu=16$ the shift $M_{\text{S}}-\re\Omega_+$ and the half-width $-\im\Omega_+$ of the exact root are $6.785\times10^{-3}$ and $5.51\times10^{-14}$, against $6.031\times10^{-3}$ and $5.84\times10^{-14}$ from Eq.~\eqref{eq:heavypole}; at $\nu=64$ they are $1.552\times10^{-3}$ and $1.170\times10^{-55}$, against $1.508\times10^{-3}$ and $1.187\times10^{-55}$. The relative errors of the shift and of the width both decrease as $1/\nu$, with no fitted parameter.

In the same limit the full homogeneous response in Eq.~\eqref{eq:Kel} tends, away from the poles, to $(e^2/4\pi^2)\,\Omega^2/(M_{\text{S}}^2-\Omega^2)$. In the sign convention of Eq.~\eqref{eq:Kel} this is the Schwinger response of Eq.~\eqref{eq:chiE} continued to real frequency at zero spatial momentum, including its contact term. Note that this is a match of a local two-point function: it does not equate sums over bundles or over spin structures.

\section{Spatial transport and the Kubo formula}\label{sec:transport}

The homogeneous calculation determines how a spatially uniform excess of axial charge disappears. A spatially varying perturbation can also spread before it decays, and the two effects can be computed in the same finite-wall model. We return to the canonical action with Dirichlet data on both tangential components of $B$ at the wall, keep the radial constraint, and derive the dispersion of the slow mode at leading order in a joint small-mass and small-momentum expansion. It is obtained from horizon regularity, by an argument which parallels step by step the membrane-paradigm \cite{Kovtun:2003wp,Iqbal:2008by} computation of the relaxation rate in \cite{Das:2022auy}, and it will allow us to identify the fixed-wall rate with the hydrodynamic one. Diffusion plus weak relaxation is of course established quasi-hydrodynamics \cite{Jimenez-Alba:2014iia,Baggioli:2023tlc,Grozdanov:2018fic}, and has the same structure as the gapped diffusive mode of \cite{Das:2022fho}; what we compute are the explicit wall coefficients. In Section~\ref{sec:kubo} we then show that the same rate follows from a Kubo formula for the scalar operator, once the limits are taken in the appropriate order.

\subsection{A two-source problem}\label{sec:twosource}

Let us take all fields proportional to $\eu^{-\iu\omega t+\iu kx}$ and define:
\begin{equation}\label{eq:masterfields}
W\equiv rG_{rt}\,,\qquad J\equiv-rf\,G_{rx}\,,\qquad\cE\equiv\omega B_x+kB_t\,,\qquad G_{tx}=-\iu\cE\,.
\end{equation}
The wall variation is $\delta S|_{\rc}=\int(W_c\,\delta B_{t,c}+J_c\,\delta B_{x,c})$, so that $n\equiv W_c$ is the density, as before, and $J_c$ is the current. The $t$, $x$ and $r$ components of Eq.~\eqref{eq:proca} give:
\begin{equation}\label{eq:system1}
W'=\frac{\nu^2}{rf}\,B_t+\frac{k}{r^3f}\,\cE\,,\qquad J'=\frac{\omega}{r^3f}\,\cE-\frac{\nu^2}{r}\,B_x\,,\qquad\nu^2r^3f\,B_r=-\iu\omega W+\iu kJ\,,
\end{equation}
and the definitions of $W$ and $J$ then imply:
\begin{equation}\label{eq:system2}
B_t'=\frac{W}{r}+\frac{-\omega^2W+\omega kJ}{\nu^2r^3f}\,,\qquad B_x'=-\frac{J}{rf}+\frac{k\omega W-k^2J}{\nu^2r^3f}\,.
\end{equation}
These four equations form a closed first-order system for $(B_t,B_x,W,J)$; $B_r$ is reconstructed and is not an independent datum. The useful combination $\cE'=kW/r-\omega J/(rf)$ is free of $1/\nu^2$, but the limit $\nu\to0$ cannot be taken directly in the system, since Maxwell theory first imposes its constraint $\omega W=kJ$.

The response to the wall sources $\mu\equiv B_{t,c}$ and $B_{x,c}$ is obtained from the two independent ingoing solutions of this system, and source-free modes are those for which both tangential components of $B$ vanish at the wall. Evaluated at the wall, the last relation in Eq.~\eqref{eq:system1} is the Ward identity $q_A\langle\cO\rangle=-\iu\omega n+\iu kJ_c$.

\subsection{Transport coefficients from horizon regularity}\label{sec:membrane}

In the ingoing coordinate $v\equiv t+\int dr/(r^2f)$, regularity at the horizon requires $B_r=B_t/(r^2f)+\text{regular}$ and $G_{rx}=G_{tx}/(r^2f)+\text{regular}$. Denoting by a subscript $h$ the value of a quantity at the horizon, we therefore have:
\begin{equation}\label{eq:horizonreg}
J_h=\frac{\iu}{\rh}\big(\omega B_{x,h}+kB_{t,h}\big)\,,\qquad-\iu\omega W_h+\iu kJ_h=\nu^2\rh\,B_{t,h}\,.
\end{equation}
Let us take a fixed $\lc$ and treat $\nu$ as the small parameter, with $k/\rh=\bigo(\nu)$ and $\omega/\rh=\bigo(\nu^2)$. The computation now proceeds in three steps, which are the same as in the four-dimensional case.

(i) The horizon relates the scalar response to the axial potential. Consider first $k=0$. By Eq.~\eqref{eq:radialconstraint}, the combination $-\iu\omega W$ is $q_A$ times the scalar momentum $\pi_\vartheta$ of Eq.~\eqref{eq:momenta}. In the present Dirichlet experiment this is the response to the scalar source; it becomes the response of the physical electric density, with the compact normalisation fixed in Section~\ref{sec:photon}, once the boundary value of the vector field is integrated over. The second relation in Eq.~\eqref{eq:horizonreg} therefore becomes $\pi_\vartheta(\rh)=q_A\rh\,B_t(\rh)$. In the hydrodynamic limit the radial electric flux $W$ is constant at leading order, since $W'=\bigo(\nu^2)$, and hence so is $\pi_\vartheta$. Evaluating it at the wall, where it is the response $\cO$, we find:
\begin{equation}\label{eq:chiralelectric}
\langle\cO\rangle=q_A\,\rh\,B_t(\rh)\,.
\end{equation}
Thus, the scalar response of the Dirichlet mode is proportional to the anomaly-induced coupling, to the value of the gauge-invariant axial potential at the horizon, and to the factor $\rh$. Note that the agreement of the leading weak-breaking rate with that of the gauged problem does not equate the correlators at finite coupling. This is the two-dimensional counterpart of the relation found in \cite{Das:2022auy}, where the electric field parallel to the background magnetic field was given by the product of the anomaly coefficient, the horizon resistivity and the horizon value of the axial potential. We shall see below that $\rh$ is indeed the resistivity of the photon sector.

(ii) Radial evolution relates the horizon potential to the density. Integrating $B_t'=W/r$ from the horizon to the wall with $W_h=n$ gives $B_{t,h}=\mu-\lc n$, up to terms of relative order $\nu^2$. In particular, at zero source $B_{t,h}=-n/\chi_c$ with $\chi_c=1/\lc$: the horizon value of the axial potential is minus the axial chemical potential.

(iii) The Ward identity closes the system. Substituting into the horizon relations in Eq.~\eqref{eq:horizonreg}, now at general $k$ and with $B_{x,h}=B_{x,c}$ at this order, we obtain:
\begin{equation}\label{eq:densityresponse}
n\simeq\frac{(\nu^2\rh+k^2/\rh)\,\mu+(k\omega/\rh)\,B_{x,c}}{\lc\,(\nu^2\rh+k^2/\rh)-\iu\omega}\,,
\end{equation}
so that the static susceptibility $\chi_c$, the conductivity $\sigma_c$ and the diffusion constant $D_c$ of the axial charge, and the dispersion relation $\omega_*(k)$ of the slow mode, are:
\begin{equation}\label{eq:transportcoeffs}
\begin{split}
\chi_c&=\frac{1}{\lc}\,,\qquad\sigma_c=\frac{1}{\rh}\,,\qquad D_c=\frac{\sigma_c}{\chi_c}=\frac{\lc}{\rh}\,,\\
\omega_*(k)&=-\iu\Gamma_c-\iu D_ck^2+\ldots\,,\qquad\Gamma_c=\rh\nu^2\lc\,.
\end{split}
\end{equation}
At $\nu=0$ Eq.~\eqref{eq:densityresponse} is the familiar conserved-density response $\chi_cD_ck^2/(D_ck^2-\iu\omega)$, and at $k=0$ it is the homogeneous Debye response of Eq.~\eqref{eq:debye}: conservation and relaxation are two controlled limits of one wall problem, and no pair of propagating modes needs to be assumed.

We can now state the hydrodynamic interpretation of the fixed-wall rate. Let us return to compact normalisation, as in Section~\ref{sec:gaugeddensity}. The physical electric field is $f_{tx}=2\pi P_c=g_V\cO$, the physical axial density is $j^t_A=n/g_A$, and the axial chemical potential is $\mu_A=j^t_A/\chi_A$ with $\chi_A=1/(g_A^2\lc)$. Eq.~\eqref{eq:chiralelectric} at zero source then becomes:
\begin{equation}\label{eq:CEEphys}
f_{tx}=-\can\,\rho_V\,\mu_A\,,\qquad\can=\frac{K}{2\pi}\,,\qquad\rho_V\equiv\frac{1}{\sigma_V}=g_V^2\,\rh\,,
\end{equation}
which is the relation $E=-\can\mu_A/\sigma$ of the overdamped regime of Section~\ref{sec:hydro}, with $f_{tx}$ in the place of $E$ and with $\sigma$ the membrane-paradigm conductivity of the vector sector. Inserting it into the anomaly equation, Eq.~\eqref{eq:operatorid}, gives:
\begin{equation}\label{eq:ratehydro}
\Gamma_c=\rh\nu^2\lc=\frac{\can^2\,\rho_V}{\chi_A}\,.
\end{equation}
Hence the leading fixed-wall rate is exactly the hydrodynamic rate of Eq.~\eqref{eq:hydrorate}. This is the two-dimensional version of the agreement found in \cite{Das:2022auy} at small magnetic field, and the derivation above parallels in the bulk the hydrodynamic calculation of Section~\ref{sec:hydro}. As in four dimensions, the agreement has a limited range: here it holds for $\nu\lc\ll1$, and the corrections in Eqs.~\eqref{eq:rateweak} and~\eqref{eq:rateDS} are not determined by the thermodynamic and transport data entering Eq.~\eqref{eq:ratehydro}. Note also that two different conductivities appear: the relaxation rate involves the resistivity $\rho_V$ of the photon sector, whereas the diffusion constant involves the axial conductivity, $D_c=\sigma_A/\chi_A$ with $\sigma_A=1/(g_A^2\rh)$.

\subsection{The Ward identity and the Kubo formula}\label{sec:kubo}

In four dimensions the relaxation rate of the axial charge is given, to leading order in the anomaly coefficient, by a Kubo formula for the topological density \cite{Das:2024efs}, of the kind familiar from the non-Abelian anomaly \cite{McLerran:1990de}, and the corresponding low-frequency susceptibility was shown there to be too soft to generate a rate from fluctuations alone. The finite wall allows a clean illustration of the two-dimensional version of this formula, and of a point emphasised in \cite{Bigazzi:2018ulg}: the topological-density response can vanish in the strict zero-frequency limit even though the axial density has a non-zero relaxation rate~\footnote{See also \cite{Iatrakis:2015fma} for topological and non-topological contributions to axial charge relaxation.}.

Let us use the canonical scalar $\vartheta$ of Section~\ref{sec:canonical} and Dirichlet data, $\lambda=0$. At the wall the on-shell action varies as $\delta S_{\text{on}}=\int(n\,\delta A_t+\cO\,\delta\vartheta)$, with $n=W_c$ and $B_t=A_t-\dot\vartheta/2\kappa$, where a dot denotes a time derivative; since the same variation in gauge-invariant variables is $\int n\,\delta B_t$, integrating by parts in time gives:
\begin{equation}\label{eq:OfromN}
\cO=\frac{\dot n}{2\kappa}\,,\qquad n(\omega)=\cK_c(\omega)\Big[A_t+\frac{\iu\omega}{2\kappa}\,\vartheta\Big]\,,\qquad\cK_{\cO\cO}(\omega)\equiv\frac{\delta\langle\cO\rangle}{\delta\vartheta}=\frac{\omega^2}{4\kappa^2}\,\cK_c(\omega)\,,
\end{equation}
where $\cK_c$ is the density response of Eq.~\eqref{eq:Kc} and $\cK_{\cO\cO}$ is the response of the scalar operator to its own source. This is consistent with the direct evaluation of the scalar momentum at the wall, $\cO=2\kappa r^3fB_r=-\iu\omega W/2\kappa$. At fixed $\lc$ and small $\nu$, Eq.~\eqref{eq:debye} gives:
\begin{equation}\label{eq:KOO}
\cK_{\cO\cO}(\omega)=\rh\,\frac{\omega^2}{\Gamma_c-\iu\omega}\,,\qquad\frac{\im\cK_{\cO\cO}(\omega)}{\omega}=\rh\,\frac{\omega^2}{\Gamma_c^2+\omega^2}\,,
\end{equation}
where the powers of the anomaly coefficient have cancelled because $4\kappa^2=\nu^2$. The analytic terms are essential: since $\rh\omega^2/(\Gamma_c-\iu\omega)=\rh[\Gamma_c+\iu\omega-\Gamma_c^2/(\Gamma_c-\iu\omega)]$, retaining only the pole term would lose the cancellation, while a real local counterterm changes $\cK_{\cO\cO}$ only by a real polynomial. Hence:
\begin{equation}\label{eq:limits}
\lim_{\nu\to0}\lim_{\omega\to0}\frac{\im\cK_{\cO\cO}}{\omega}=0\,,\qquad\lim_{\omega\to0}\lim_{\nu\to0}\frac{\im\cK_{\cO\cO}}{\omega}=\rh\,,
\end{equation}
with an intermediate window $\Gamma_c/\rh\ll|\omega|/\rh\ll\min(1,1/\lc)$ in which the slope is approximately $\rh$. A strict DC topological response and an axial relaxation pole thus measure different limiting information.

The second limit in Eq.~\eqref{eq:limits} is the one which enters the Kubo formula. Indeed, the formula of \cite{Das:2024efs} is perturbative in the anomaly coefficient, so that the correlator of the topological density is to be evaluated in the theory without the anomaly, that is, with $\nu\to0$ first. In the present canonical normalisation, where the Ward identity is $\partial_ij^i_A=q_A\cO$, it takes the form:
\begin{equation}\label{eq:kubo}
\Gamma_c=\frac{q_A^2}{\chi_c}\,\lim_{\omega\to0}\lim_{\nu\to0}\frac{\im\cK_{\cO\cO}(\omega)}{\omega}=\frac{q_A^2\,\rh}{\chi_c}=\rh\nu^2\lc\,,
\end{equation}
which reproduces the fixed-wall rate of Eq.~\eqref{eq:debye}. The low-frequency slope $\rh$ of the scalar spectral function is the Kubo definition of the resistivity of the photon sector, in agreement with Eq.~\eqref{eq:CEEphys}; it is the universal membrane-paradigm value for a massless scalar on the BTZ horizon \cite{Iqbal:2008by}. Eq.~\eqref{eq:limits} then says that, once the anomaly is taken into account to all orders, the axial pole at $-\iu\Gamma_c$ itself removes this slope at frequencies below $\Gamma_c$. Thus, the Kubo formula and the vanishing of the strict zero-frequency response are compatible: they correspond to the two orders of the limits $\omega\to0$ and $\nu\to0$ in Eq.~\eqref{eq:limits}.

The normalisation matters too. At fixed integer $K$ the compactly normalised density is $\cO_{\thc}=(g_V/2\pi)\cO$, so that its spectral slope is $(g_V/2\pi)^2$ times the canonical one, and the weak-breaking limit depends on how $\nu\to0$ is reached, as discussed in Section~\ref{sec:canonical}. If $g_V\to0$ at fixed $g_A$ the compact slope vanishes as $\nu^2$ in either order of limits. If instead $g_A\to0$ at fixed $g_V$, which is the path on which the gauged slow pole of Section~\ref{sec:photon} has a fixed $\eta_c$, the second limit in Eq.~\eqref{eq:limits} gives the finite slope $\rh(g_V/2\pi)^2$. The integer anomaly therefore does not fix a universal topological diffusion constant.

\section{Discussion}\label{sec:discussion}

\begin{figure}[t]
\centering
\begin{tikzpicture}[>=Stealth, font=\small,
  box/.style={draw, rounded corners=2pt, align=flush center, text width=4.6cm, inner sep=4pt, minimum height=1.5cm},
  lab/.style={font=\footnotesize, inner sep=2pt}]
  \node[box, text width=9.6cm, minimum height=1.15cm] (an) at (0,0) {\textbf{2D chiral anomaly:}\enspace$\partial_ij^i_A=2q\,\jm$\\ fixes what changes the axial charge, not how fast it relaxes};
  \node (hl) at (-4.95,-1.5) {field theory};
  \node (hr) at (4.95,-1.5) {holographic model};
  \draw[->] ($(an.south)+(-3.2,0)$) -- (hl.north);
  \draw[->] ($(an.south)+(3.2,0)$) -- (hr.north);
  \node[box] (L1) at (-4.95,-2.85) {Four dimensions, strong $B$:\\ lowest Landau level\\ {\footnotesize Section~\ref{sec:LLL}}};
  \node[box] (L2) at (-4.95,-5.65) {Hydrodynamic estimate\\ $\Gamma_A=\can^2\rho/\chi_A$\\ {\footnotesize Section~\ref{sec:hydro}}};
  \node[box] (L3) at (-4.95,-8.45) {Massless Schwinger model\\ oscillation at $M=eq/\sqrt{\pi}$\\ {\footnotesize Section~\ref{sec:boson}}};
  \node[box, draw=blue!50!black] (R1) at (4.95,-2.85) {Asymptotic boundary\\ $\Gamma=2\pi T\nu$\\ {\footnotesize Section~\ref{sec:asymptotic}}};
  \node[box, draw=red!50!black] (R2) at (4.95,-5.65) {Finite wall, fixed $B_t$\\ $\Gamma=2\pi T\nu^2\lc$\\ {\footnotesize Sections~\ref{sec:wall} and~\ref{sec:transport}}};
  \node[box] (R3) at (4.95,-8.45) {Dynamical boundary photon\\ $\partial_ij^i_A=Kf_{tx}/2\pi$\\ {\footnotesize Section~\ref{sec:photon}}};
  \draw[->] ($(L1.south)+(-1.6,0)$) -- ($(L2.north)+(-1.6,0)$) node[midway, right, lab] {the factor $B^2$ cancels};
  \draw[<->] ($(R1.south)+(-1.6,0)$) -- ($(R2.north)+(-1.6,0)$) node[midway, right, lab, align=left] {$2\pi T\nu\tanh(\nu\lc)$: boundary\\ condition, not running};
  \draw[->] (L1.south east) -- (R2.north west) node[midway, sloped, above, lab] {wall $\leftrightarrow$ Landau scale};
  \draw[->] (R2.west) -- (L2.east) node[midway, above, lab] {same rate, $\rho=\rho_V$ of the horizon};
  \draw[->] (R3.north west) -- (L2.south east) node[midway, sloped, above, lab] {small $\nu$: same damped oscillator};
  \draw[->] (R3.west) -- (L3.east) node[midway, above, lab] {large $\nu$: pole at $M_{\text{S}}$} node[midway, below, lab] {width $\propto\eu^{-2\nu\varrho_c}$};
\end{tikzpicture}
\caption{Summary: the anomaly fixes what changes the axial charge. The rate depends on the dynamics which is added to it (left) and, in the holographic model of Section~\ref{sec:model}, on the boundary condition (right); the colours of the two boundaries are those of Figure~\ref{fig:radial}. The arrows between the columns show which holographic result reproduces which field-theory one, and how the wall is interpreted in four dimensions.}
\label{fig:summary}
\end{figure}
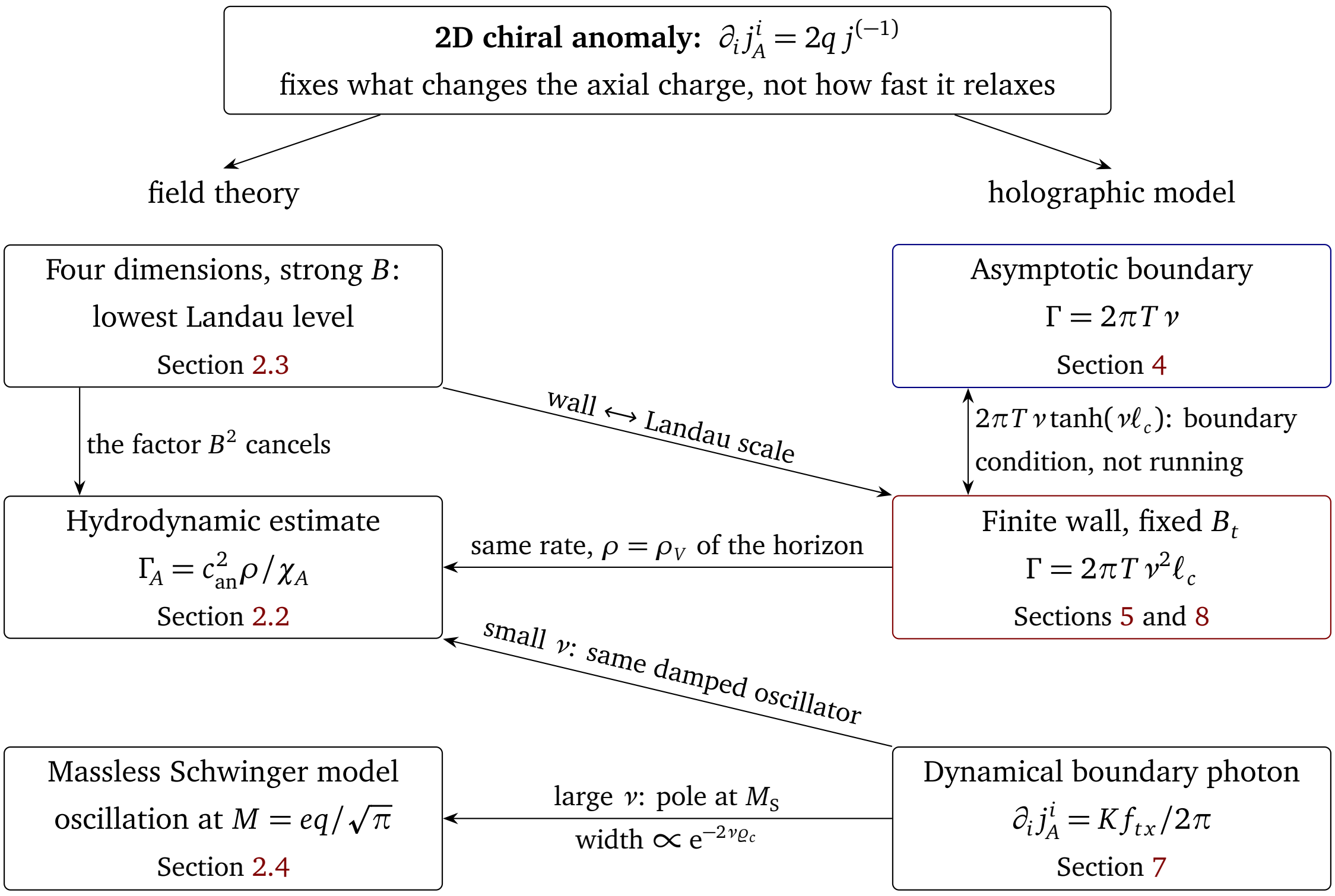

In this work we have studied the two-dimensional analogue of the problem considered in \cite{Das:2022auy}: an axial current whose non-conservation is saturated by a dynamical operator, here the current $\jm$ of a $(-1)$-form symmetry, which at the massless point is gauged in the sense of \cite{Aloni:2024jpb}. Because the anomaly is linear in this current, a minimal compact Maxwell--BF model in $\AdS_3$ realises it with a quadratic action, so that every source, sign and boundary term could be followed exactly. This allowed us to separate the Ward identity, with its quantised coefficient, from the kinetic data and the boundary conditions which determine the spectrum. The logical structure of the paper is summarised in Figure~\ref{fig:summary}.

The main conclusion is that the anomaly fixes what changes the axial charge, but not how fast it relaxes: the rate is set by the dynamics which is added to the Ward identity and, in the holographic model, by where and how the boundary condition is imposed. With asymptotic boundary conditions the rate is $2\pi T\nu$, linear in the anomaly coefficient. With the source held fixed at a wall at finite radius it is instead, to leading order, $2\pi T\nu^2\log(\rc/\rh)$, which is exactly the hydrodynamic rate $\can^2\rho/\chi_A$, with the resistivity supplied by the horizon; at non-zero momentum the same wall problem gives diffusion with $D_c=\lc/\rh$. The two rates are joined by the crossover $2\pi T\nu\tanh[\nu\log(\rc/\rh)]$, along which the weight of the pole decays as $\sech^2x$, and the exact integration of the radial shell shows that this crossover reflects the boundary condition at the outer surface and not the running of a fixed theory. Once the boundary photon is dynamical, the axial density becomes the damped oscillator of the hydrodynamic estimate, and in a controlled limit the electric pole reaches the Schwinger mass, with a width which is exponentially small in the product of the bulk mass and the proper distance to the horizon. Finally, the fixed-wall rate follows from a Kubo formula for the scalar operator, provided the anomaly is switched off before the zero-frequency limit is taken.

The individual ingredients of this analysis, namely the St\"uckelberg description of a non-conserved current, the thermal correlators of the massive sector, mixed boundary conditions and holographic Wilsonian flows, are established, and we have cited them where they are used. Massive $p$-forms with mixed boundary conditions have recently been treated in generality in \cite{Pinheiro:2025fqg,Pinheiro:2026ihi}, where the marginal case of a one-form in $\AdS_3$ is set aside because its two radial falloffs coalesce~\footnote{The self-dual sector discussed in \cite{Pinheiro:2025fqg} should not be confused with our case: it is a block with effective parameter three of a system whose physical parameter differs from three.}. What the present analysis adds is the treatment of precisely this marginal case at a finite wall, its exact shell interpretation, the compact gauged ensemble in which the anomaly becomes an operator identity, the identification of the resulting rates with hydrodynamics, and the matching of the electric pole to the Schwinger mass at non-zero temperature. To our knowledge these results are new.

The reduction of Section~\ref{sec:LLL} suggests how these results bear on the four-dimensional problem. At weak field the rate grows as $B^2$, Eq.~\eqref{eq:4drate}. Once the Landau scale $\LamL=\sqrt{qB}$ exceeds the temperature, the charged matter is two-dimensional, and the region near the horizon of the magnetised brane is the product of a BTZ black hole and the transverse plane, on which the axial field has a constant mass $\nu$. If the outer geometry does no more than supply a mixed boundary condition at the top of this region, Eqs.~\eqref{eq:rateDS} and~\eqref{eq:lcLLL} give, in the overdamped regime:
\begin{equation}\label{eq:strongfield}
\Gamma_A\simeq2\pi T\,\nu\,\tanh\Big[\nu\log\frac{\LamL}{T}+\bigo(\nu)\Big]\,.
\end{equation}
Thus, the rate would grow only logarithmically with the field, and would then saturate at $2\pi T\nu$ while its spectral weight decays. At finite gauge coupling $e^2=e_4^2\,qB/2\pi$ grows with the field, and the pole of Section~\ref{sec:electricpole} then describes the massive photon of the lowest Landau level, with a linewidth set by the horizon. We emphasise that Eq.~\eqref{eq:strongfield} is an expectation and not a result. Testing it, and fixing the mass $\nu$ and the boundary condition at the top of the BTZ region, requires solving the model of \cite{Das:2022auy} on the magnetic brane of \cite{DHoker:2009mm}, where the mass of the axial field varies with the radius outside the BTZ region. This is the most direct extension of the present work, and we leave it for the future. Holographic studies of anomalous transport in a background magnetic field, in which the gauge field is external and not dynamical, include \cite{Basar:2012gh,Landsteiner:2014vua,Ammon:2020rvg}.

Several other directions remain open. The most important is the microscopic identification of the boundary theory with a Schwinger-type model: we have matched the homogeneous two-point function of the electric field, including its contact term, but not the fermionic partition function, its dependence on the spin structure or its line operators. Going beyond the quadratic model requires additional interactions, such as a charged scalar producing a radially varying mass, a non-linear electrodynamics or a dynamical metric, each of which introduces data that the anomaly does not determine. The exact results obtained here provide benchmarks for such extensions, as does the real-time chiral dynamics of the massive Schwinger model, which is accessible to quantum simulation \cite{Kharzeev:2020kgc,Ikeda:2024rtc}. We have also worked with one specific compact ensemble, with independently compact axial and vector fields and boundary gauge fields of zero flux; the global structure of the two-dimensional theory, including sectors of non-zero flux, the faithful global form of its symmetry group and the gauging of its discrete symmetries, deserves a separate treatment \cite{Kapustin:2014gua}. Finally, it would be interesting to revisit the construction of \cite{Das:2022auy}, where the boundary conditions were also imposed at a cutoff with a marginal double-trace coupling, in the light of the crossover found here, to compare the real-time response with lattice studies of chiral transport \cite{Das:2023nwl}, and to construct for the two-dimensional problem a dissipative effective action of the kind proposed in \cite{Das:2022fho}.

\section*{Acknowledgements}

AD is grateful to Gabriel Arenas-Henriquez, Ruth Gregory, Nabil Iqbal and Napat Poovuttikul for many insightful discussions during the earlier stages of this work. SUI is grateful to Tibra Ali for his genuine interest in the progress of this work, his constant encouragement, and his continued support. AD acknowledges support from a recently concluded STFC Consolidated Grant ST/T000600/1 -- ``Particle Theory at the Higgs Centre''. The work of AD is supported by the research grant ANRF/ECRG/2024/000247/PMS from the Anusandhan National Research Foundation (ANRF), India. SUI thanks the ICTP Physics Without Frontiers Bangladesh Program for initiating the collaboration that led to this paper. 

\section*{Statement of AI usage}
We acknowledge the use of ChatGPT models 5.6/6.0 (OpenAI) and Claude Opus 5.0/5.5 (Anthropic) for independent cross-checks, drawing figures and assisting in writing parts of the manuscript. We would also like to declare that the title of the manuscript was suggested by Claude and we liked it! All the results were independently derived and verified by the authors -- who take sole responsibility for the material presented in this manuscript.

\section*{Declarations}

There is no underlying data associated with this research -- the numerical checks use only the equations stated in the text. The authors declare that they have no financial or non-financial competing interests relevant to the content of this article. For the purpose of open access, the authors have applied a Creative Commons Attribution (CC BY) licence to any Author Accepted Manuscript version arising from this submission.

\bibliographystyle{SciPost_bib}
\bibliography{2D_chiral_anomaly-short_N}

\end{document}